\documentclass[letterpaper, english, aps, prl, reprint, twocolumn, superscriptaddress, floatfix]{revtex4-2}
\usepackage[T1]{fontenc}
\usepackage{color}
\usepackage{amsmath}
\usepackage{amssymb}
\usepackage{bm}
\usepackage{graphicx}
\usepackage{multirow}
\usepackage{booktabs}
\usepackage{capt-of}
\usepackage{babel}
\usepackage{calc}
\usepackage{dcolumn}
\usepackage{textcomp}
\usepackage{gensymb}
\usepackage{etoolbox}
\usepackage{mathrsfs}
\makeatletter
\usepackage[colorlinks=true, pdfstartview=FitV, linkcolor=blue, citecolor=blue, urlcolor=blue]{hyperref}
\renewcommand{\fnum@figure}{FIG. \thefigure}
\renewcommand{\fnum@table}{TABLE \thetable}

\makeatother

\newcommand{\T}{\mathcal{T}}

\newcommand{\bk}{\boldsymbol{k}}

\newcommand{\sop}[2]{[#1\mathbin{\|}#2]}
\newcommand{\nvec}{\bm{n}}
\begin{document}
\setlength{\abovecaptionskip}{3pt}
\title{Twisted Antiferromagnetic Bilayers: An Ideal Platform for Odd-Parity Magnetism}
\author{Yichen Liu}
\thanks{These authors contributed equally to this work.}
\author{Junxi Yu}
\thanks{These authors contributed equally to this work.}
\author{Cheng-Cheng Liu}
\email{ccliu@bit.edu.cn}
\affiliation{Centre for Quantum Physics, Key Laboratory of Advanced Optoelectronic Quantum Architecture and Measurement (MOE), School of Physics, Beijing Institute of Technology, Beijing 100081, China}
\begin{abstract}
Odd-parity magnets have recently emerged as a distinct class of compensated magnets with unconventional spin responses. However, a general and tunable platform for their realization remains elusive. Here, we show that twisting two collinear antiferromagnetic van der Waals monolayers with in-plane moments provides a versatile route to coplanar odd-parity magnetism. Through a complete spin-group classification, we establish how monolayer symmetry and stacking operations, including twisting, sliding, and layer flipping, govern the emergence of $p$- and $f$-wave spin polarization. We construct tight-binding models with spin-dependent interlayer hopping for $p$- and $f$-wave twisted odd-parity magnets and demonstrate that, in contrast to twisted altermagnets, odd-parity spin polarization requires interlayer hybridization. First-principles calculations predict $p$- and $f$-wave magnetism in twisted CoPS$_3$ and twisted MnPSe$_3$ bilayers, respectively. We further demonstrate that the Edelstein response in the former and the second-order spin current in the latter can be tuned in magnitude and reversed in sign by varying the twist angle or the gate-controlled chemical potential. Our results establish twisted antiferromagnetic bilayers as a general and highly tunable platform for engineering odd-parity magnetism and its emergent properties.
\end{abstract}

\maketitle

\textit{Introduction---}Odd-parity magnets~\cite{Hellenes2023,Hayami2020,Yu2025,SongSwitch2025,Yamada2025,Cheng2026,SimRachel2026,Lin2026,Leeb2026,Zhuang2025,ZengOdd2026,LuoCriteria2026,HuangFloquet2026,ZhuFloquet2026,LiuFloquet2026,ZhangFloquet2026,LiFloquet2026,LiuHierarchy2026,Bai2026,ZhangMagnon2026,EtoMagnon2026,YuTransport2026,Gonzalez2024,Chakraborty2025,Alvarez2025,Brekke2024,Ezawa2025,Khodas2026,Nagae2025,LuoHidden2026,Sivianes2025,Sukhachov2024} have recently attracted considerable attention as counterparts to even-parity altermagnets~\cite{Smejkal2022,SmejkalReview2022}. They constitute a distinct class of compensated magnets characterized by nonrelativistic spin polarization that is odd in momentum. Specifically, in coplanar odd-parity magnets, states at opposite momenta carry opposite spin projections normal to the magnetic plane~\cite{Hellenes2023,Yu2025,SongSwitch2025,Yamada2025}. This momentum-space spin texture can give rise to a nonrelativistic Edelstein effect~\cite{Gonzalez2024,Chakraborty2025,Alvarez2025,SimRachel2026}, i.e., a current-induced spin accumulation, as an
applied electric field induces opposite changes in the occupations of states at opposite momenta. Moreover, odd-parity magnets obey distinctive charge--spin selection rules governing nonlinear spin currents~\cite{YuTransport2026}. They have also been predicted to exhibit unconventional spin transport~\cite{Brekke2024,Ezawa2025,Bai2026}, superconductivity~\cite{Khodas2026,Nagae2025,LuoHidden2026}, and optical and impurity responses~\cite{Sivianes2025,Sukhachov2024}.

\begin{figure}[t]
\centering
\includegraphics[width=0.45\textwidth]{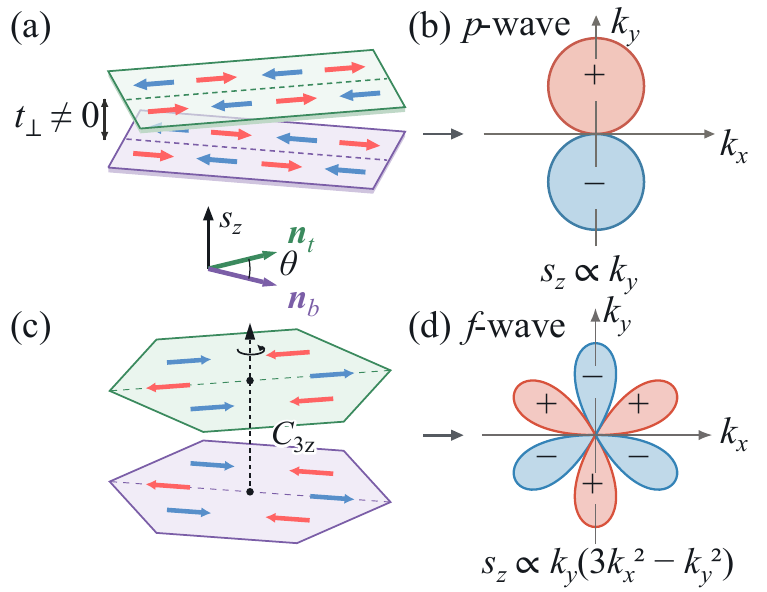}
\caption{Odd-parity magnetism in twisted antiferromagnetic bilayers. (a) A twisted rectangular bilayer, in which the bottom and top layers host in-plane collinear antiferromagnetic order with N\'eel vectors $\nvec_b$ and $\nvec_t$, respectively, forming a noncollinear coplanar magnetic configuration. In the presence of interlayer hopping $t_\perp\neq 0$, this bilayer exhibits $p$-wave spin polarization, e.g., $s_z(\bk)\propto k_y$, where $s_z$ denotes the spin expectation value normal to the magnetic plane, as shown in (b). (c) A twisted triangular or hexagonal bilayer, which retains threefold rotational symmetry $C_{3z}$ and gives rise to $f$-wave spin polarization, e.g., $s_z(\bk)\propto k_y(3k_x^2-k_y^2)$, as shown in (d). In (b) and (d), red and blue lobes denote positive and negative $s_z$, respectively.}
\label{fig:construction}
\end{figure}

Twisting provides a powerful degree of freedom for engineering the electronic properties of two-dimensional (2D) van der Waals (vdW) materials~\cite{Cao2018,Andrei2020}. In magnetic vdW systems, twisted bilayers have emerged as an ideal platform for altermagnetism~\cite{LiuTwist2024,He2023,Sheoran2024,Pan2024,ZengStack2024,Chen2026,RuizCrPS2026,RuizMetal2026}, enabling the realization of $d$-, $g$-, and $i$-wave altermagnets with tunable spin splitting and spin transport. These advances raise a natural question: Can twist engineering provide a general route to realizing and controlling odd-parity magnetism? Addressing this question requires understanding under what symmetry conditions two collinear antiferromagnetic monolayers can collectively develop an odd-parity spin polarization absent in either constituent layer and how different odd-parity harmonics and their associated spin responses can be engineered.

In this Letter, we establish twisted antiferromagnetic bilayers as a general and highly tunable platform for realizing odd-parity magnetism. Specifically, we twist two collinear antiferromagnetic vdW monolayers with in-plane moments to obtain a noncollinear coplanar magnetic configuration [Fig.~\ref{fig:construction}]. Through a complete spin-group classification, we show that appropriate stacking operations can enable odd-parity spin polarization irrespective of the crystallographic point group of the constituent monolayers. Monolayer symmetry, together with twisting, sliding, and layer flipping, determines the allowed $p$- and $f$-wave spin-polarization patterns. Furthermore, we construct twisted tight-binding models for both symmetry classes and demonstrate that, in contrast to twisted altermagnets, interlayer hybridization is essential for generating odd-parity spin polarization. Density functional theory (DFT) calculations on twisted CoPS$_3$ and twisted MnPSe$_3$ bilayers validate this approach, predicting $p$- and $f$-wave odd-parity magnetism, respectively. Taking the Edelstein effect in the $p$-wave case and the second-order spin current in the $f$-wave case as examples, we further show that both responses can be tuned in magnitude and reversed in sign by varying the twist angle or the gate-controlled chemical potential, demonstrating the high tunability of twisted odd-parity magnets.

\textit{Spin-group classification---}We consider a twisted bilayer built from two copies of a collinear antiferromagnetic vdW monolayer with in-plane moments. In layered vdW magnets, magnetic anisotropy favors specific moment orientations, while the interlayer exchange is typically much weaker than the intralayer exchange~\cite{Burch2018,Gibertini2019,Wang2022}. At large twist angles, the dominant intralayer exchange stiffness favors spatially uniform collinear order within each layer~\cite{Hejazi2020,Song2021,Xu2022}. When the N\'eel axes are locked to their respective lattices, twisting can thus generate a noncollinear coplanar configuration with nonparallel in-plane N\'eel vectors $\nvec_b$ and $\nvec_t$ [Fig.~\ref{fig:construction}(a)]. In the nonrelativistic limit, spin and spatial operations decouple and are described by spin-group operations $\sop{U^s}{h}$~\cite{Brinkman1966,LiuSpin2022}, where $U^s$ and $h$ act in spin space and real space, respectively. For coplanar magnetic order with time-reversal-symmetric hopping, the bilayer always possesses the spin-only symmetry $\sop{C_{2z}^s\T}{E}$~\cite{Hellenes2023,Yu2025}, where $\T$ is time reversal and $C_{2z}^s$ is a twofold spin rotation about the normal to the magnetic plane. $C_{2z}^s$ leaves the out-of-plane spin component $s_z$ invariant whereas $\T$ reverses both $\bk$ and $s_z$, enforcing the odd-parity relation
\begin{equation}
s_z(-\bk)=-s_z(\bk).
\label{eq:odd-parity}
\end{equation}
Consequently, the following symmetry classification applies to arbitrary noncollinear in-plane N\'eel vectors, irrespective of their relative angle.

For a direct twist by a generic angle $\theta$ about a common center, all improper symmetries (such as inversion and mirror reflections) are broken~\cite{LiuTwist2024}, as detailed in the Supplemental Material (SM)~\cite{SM}, so the twisted bilayer belongs to one of the crystallographic point groups $C_n$ or $D_n$ with $n=1,2,3,4,6$. A layer-preserving operation $C_{nz}$ either maps each magnetic sublattice onto itself or exchanges the two opposite-spin sublattices within each layer. In the former, its spin-space partner is the identity $E^s$, whereas in the latter, the accompanying spin rotation must simultaneously reverse the nonparallel in-plane moments of both layers, which uniquely selects a twofold spin rotation $C_{2z}^s$ about the $z$ axis. Both $\sop{E^s}{C_{nz}}$ and $\sop{C_{2z}^s}{C_{nz}}$ leave $s_z$ invariant, yielding
\begin{equation}
s_z(C_{nz}\bk)=s_z(\bk).
\label{eq:cnz}
\end{equation}
For any $C_n$ or $D_n$ bilayer with even $n$ ($n=2,4,6$), the presence of $C_{2z}$ symmetry implies $s_z(-\bk)=s_z(\bk)$ by Eq.~\eqref{eq:cnz}. Together with Eq.~\eqref{eq:odd-parity}, this enforces $s_z(\bk)=0$, thereby precluding odd-parity spin polarization. Consequently, only the four proper crystallographic point groups $C_1$, $C_{2\parallel}$, $C_3$, and $D_3$ allow odd-parity spin polarization.  Their spin layer point groups (SLPGs) are listed in Table~\ref{tab:bilayer-groups} (see SM~\cite{SM}). Near $\Gamma$, $C_1$ permits the linear $p$-wave basis functions $k_x$ and $k_y$, whereas $C_3$ forbids linear terms and allows the cubic $f$-wave basis functions $k_x(k_x^2-3k_y^2)$ and $k_y(3k_x^2-k_y^2)$. Furthermore, a layer-exchanging twofold rotation $C_{2\parallel}$ maps the bottom-layer N\'eel vector $\nvec_b$ onto the top-layer direction $\pm\nvec_t$ and vice versa, requiring a twofold spin rotation $C_{2\pm}^s$ about $\nvec_b\pm\nvec_t$ that reverses $s_z$, yielding
\begin{equation}
s_z(C_{2\parallel}\bk)=-s_z(\bk).
\label{eq:c2p}
\end{equation}
With the $x$ axis chosen along $C_{2\parallel}$, Eq.~\eqref{eq:c2p} constrains the leading-order spin polarization to $s_z(\bk)\propto k_y$ for $C_{2\parallel}$ and $s_z(\bk)\propto k_y(3k_x^2-k_y^2)$ for $D_3$ [Figs.~\ref{fig:construction}(b) and 1(d)].

\begin{table}[!t]
\centering
\caption{Spin-group classification of twisted odd-parity magnets. Listed are the proper crystallographic point groups (PGs), the corresponding spin layer point groups (SLPGs), the lowest-order symmetry-allowed harmonics of $s_z(\bk)$ near $\Gamma$, and their wave types. Left superscripts $1$ and $2$ denote $E^s$ and $C_{2\pm}^s$, respectively. For $C_{2\parallel}$ and $D_3$, the $x$ axis is chosen along a layer-exchanging twofold axis.}
\label{tab:bilayer-groups}
\footnotesize
\setlength{\tabcolsep}{2.5pt}
\renewcommand{\arraystretch}{1.08}
\begin{ruledtabular}
\begin{tabular}{@{}lccc@{}}
\textbf{Bilayer PG} & \textbf{SLPG} & $s_z(\bk)$ & \textbf{Wave}\\
\colrule
$C_1$ & $^{1}1$ & $k_x,\ k_y$ & $p$-wave\\
$C_{2\parallel}$ & $^{2}2$ & $k_y$ & $p$-wave\\[2pt]
$C_3$ & $^{1}3$ & $\begin{array}{@{}c@{}}k_x(k_x^2-3k_y^2),\\k_y(3k_x^2-k_y^2)\end{array}$ & $f$-wave\\[2pt]
$D_3$ & $^{1}3^{2}2$ & $k_y(3k_x^2-k_y^2)$ & $f$-wave
\end{tabular}
\end{ruledtabular}
\end{table}

Although direct twisting forbids odd-parity spin polarization whenever an even-fold rotation ($C_{2z}$, $C_{4z}$, or $C_{6z}$) survives, interlayer sliding can break all such symmetries and unlock $p$-wave spin polarization, extending this construction to all crystallographic layer point groups without additional monolayer symmetry requirements (see SM~\cite{SM}). Alternatively, flipping one monolayer before twisting introduces a layer-exchanging $C_{2\parallel}$ symmetry~\cite{LiuTwist2024}, converting the SLPGs $^{1}1$ and $^{1}3$ into $^{2}2$ and $^{1}3^{2}2$, respectively. By Eq.~\eqref{eq:c2p}, any momentum along the $C_{2\parallel}$ axis satisfies $C_{2\parallel}\bk=\bk$, enforcing $s_z(\bk)=0$ along this axis and its $C_{3z}$-related counterparts in $D_3$. It further selects a single $p$- or $f$-wave harmonic for $C_{2\parallel}$ or $D_3$, respectively.

The spin-only symmetry $\sop{C_{2z}^s\T}{E}$ requires the in-plane spin to be even in momentum, $\bm{s}_{\parallel}(-\bk)=\bm{s}_{\parallel}(\bk)$. If the bilayer additionally preserves the combined symmetry of time reversal and translation, $\T\bm\tau$, the in-plane spin must be odd in momentum, $\bm{s}_{\parallel}(-\bk)=-\bm{s}_{\parallel}(\bk)$. Together, these constraints force $\bm{s}_{\parallel}(\bk)=0$, leaving only the out-of-plane spin component. Since both symmetries impose Eq.~\eqref{eq:odd-parity} on $s_z(\bk)$, the classification in Table~\ref{tab:bilayer-groups} remains unchanged (see SM~\cite{SM}).

\textit{Twisted tight-binding models---}To illustrate our design principles, we construct tight-binding models of $p$- and $f$-wave twisted bilayers on a centered square lattice and a honeycomb lattice, respectively. We first consider a collinear antiferromagnetic monolayer $\ell$ with one orbital per site. Its Hamiltonian reads
\begin{equation}
h_\ell(\bk)=h_0(\bk)+JM_\ell,\quad
M_\ell=\tau_z\otimes(\nvec_\ell\cdot\bm\sigma).
\label{eq:mono}
\end{equation}
Here, $h_0(\bk)$ denotes the spin-independent part of the monolayer Hamiltonian, while $JM_\ell$ describes a staggered exchange field of strength $J$ with a unit N\'eel vector $\nvec_\ell$. The Pauli matrices $\tau_i$ and $\sigma_i$ act in sublattice and spin space, respectively.

We now introduce a twist between two such monolayers. We define the twist angle as $\theta=\phi_t-\phi_b$, where $\phi_t$ and $\phi_b$ are the counterclockwise rotation angles of the top and bottom layers relative to a common reference. With the bottom layer fixed, we rotate the lattice of the top layer and its N\'eel vector counterclockwise by $\theta$ about $z$. The lattice rotation replaces $\bk$ by $R(-\theta)\bk$ in $h_0$, while the spin rotation gives \mbox{$\nvec_t\cdot\bm\sigma=e^{-i\theta\sigma_z/2}(\nvec_b\cdot\bm\sigma)e^{i\theta\sigma_z/2}$}. The tight-binding Hamiltonian of the twisted bilayer then takes the block form
\begin{equation}
H(\bk)=\begin{pmatrix}
h_0[R(-\theta)\bk]+JM_t&T\\
T^\dagger&h_0(\bk)+JM_b
\end{pmatrix},
\label{eq:models}
\end{equation}
where $T$ describes the interlayer coupling. For brevity, the folded momentum indices in the common supercell are suppressed (see SM~\cite{SM}).

The two local spin channels at a magnetic site can differ in orbital character, leading to spin-dependent interlayer hopping. Motivated by our analysis of local stacking configurations~\cite{Bistritzer2011,YuTwist2025,YuMoireStudio2026} and first-principles calculations, we propose a simple factorized form for the interlayer hopping (see SM~\cite{SM}),
\begin{equation}
T=(I+\eta_t M_t)\,T_0\,(I+\eta_b M_b),
\label{eq:hopping}
\end{equation}
where the small dimensionless parameters $\eta_t$ and $\eta_b$ characterize the spin-dependent corrections to the interlayer hopping associated with the top and bottom layers, respectively. Here, $T_0$ denotes the spin-independent interlayer hopping matrix constructed within the two-center approximation~\cite{Jung2014,Koshino2018}.

\begin{figure}[!t]
\centering
\includegraphics[width=\columnwidth]{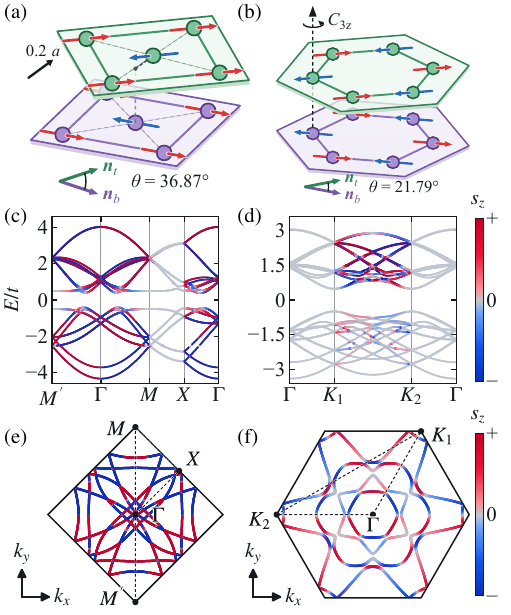}
\caption{Tight-binding models for $p$- and $f$-wave twisted odd-parity magnets. (a) A twisted bilayer of a centered square lattice at the angle of the smallest commensurate supercell, $36.87^\circ$, with a relative shift of $0.2a$ along $y$ that breaks $C_{2z}$, where $a$ is the monolayer lattice constant. (b) A twisted bilayer of a honeycomb lattice at its largest commensurate angle of $21.79^\circ$, preserving $C_{3z}$ symmetry. Purple and green distinguish the bottom ($\nvec_b$) and top ($\nvec_t$) layers, and red and blue arrows indicate opposite magnetic moments in each layer. (c),(d) Spin-resolved band structures of the twisted square and twisted honeycomb bilayers, respectively. (e),(f) Corresponding isoenergy contours at $\mu/t=-1.0$. Red and blue denote positive and negative $s_z(\bk)$, averaged over degenerate multiplets. The exchange strength is $J=0.5t$.}
\label{fig:model}
\end{figure}

Interlayer hybridization is essential for the emergence of odd-parity magnetism in our systems, in contrast to twisted altermagnets~\cite{LiuTwist2024,He2023}. For $T=0$, the two layers are decoupled, and each monolayer preserves spin-rotation symmetry about its in-plane N\'eel vector $\nvec_\ell$. Its eigenstates can therefore be chosen to have spin projections along $\pm\nvec_\ell$, yielding zero out-of-plane spin polarization upon averaging over each degenerate multiplet (see SM~\cite{SM}). For $T=T_0\neq0$, spin-independent interlayer hopping hybridizes states with different spin quantization axes. Although the hopping itself conserves spin, the coupled bilayer no longer conserves either spin projection. Such hybridization alone suffices to generate both $p$- and $f$-wave spin polarization in our models. We retain the spin-dependent corrections in Eq.~\eqref{eq:hopping} to account for the distinct orbital character of the local spin channels in magnetic materials.

For the $p$-wave realization [Fig.~\ref{fig:model}(a)], we choose a centered rectangular lattice in the square limit ($a=b$). With the bottom layer fixed, we rotate the top layer and its N\'eel vector about a common rotation center. We take the $x$ axis along $\nvec_t+\nvec_b$. Sliding the top layer along $y$ breaks $C_{2z}$ while preserving the layer-exchanging symmetry $\sop{C_{2x}^s}{C_{2x}}$, which enforces $s_{z}(k_{x},-k_{y})=-s_{z}(k_{x},k_{y})$, yielding the $p_y$-wave spin polarization pattern shown in Figs.~\ref{fig:model}(c) and~\ref{fig:model}(e).

For the $f$-wave realization [Fig.~\ref{fig:model}(b)], we rotate the top honeycomb layer together with its N\'eel vector about a common $A$ site. This stacking preserves the threefold rotation $\sop{E^s}{C_{3z}}$ and a layer-exchanging twofold rotation $\sop{C_{2+}^s}{C_{2\parallel}}$, while eliminating the sixfold rotational symmetry about a hexagon center. These operations generate the SLPG $^{1}3^{2}2$, yielding the $f$-wave spin-polarization pattern shown in Figs.~\ref{fig:model}(d) and~\ref{fig:model}(f), consistent with the classification in Table~\ref{tab:bilayer-groups}.

\begin{figure}[tbp]
\centering
\makebox[0.95\columnwidth][r]{\includegraphics[width=0.97305\columnwidth]{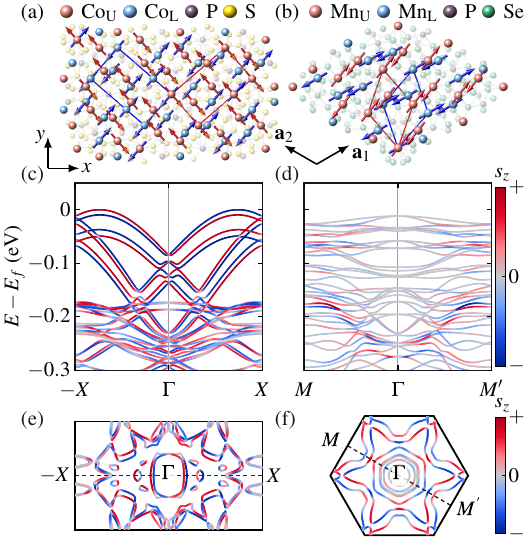}}
\caption{Twisted odd-parity magnetic materials: twisted CoPS$_3$ and twisted MnPSe$_3$ bilayers. Magnetic structures of (a) CoPS$_3$ at $\theta=81.79^\circ$ of the smallest commensurate supercell and (b) MnPSe$_3$ at the largest commensurate angle $\theta=21.79^\circ$. Nonmagnetic atoms are shown semitransparently for clarity. Blue and red arrows and frames denote the magnetic moments and monolayer unit cells of the bottom and top layers, respectively. (c),(d) First-principles spin-resolved band structures. (e),(f) Isoenergy contours at $E-E_f=-0.2$~eV, exhibiting $p_x$-wave and $f$-wave spin polarization in twisted CoPS$_3$ and twisted MnPSe$_3$ bilayers, respectively. Dashed lines mark the momentum-space cuts in (c),(d). Red and blue denote positive and negative $s_z$, respectively.}
\label{fig:material}
\end{figure}

\textit{Materials---}We further validate our proposal using DFT calculations on two examples, i.e., twisted CoPS$_3$ and twisted MnPSe$_3$ bilayers [Fig.~\ref{fig:material}]. In both materials, intralayer exchange dominates over interlayer exchange at large twist angles~\cite{Hejazi2020}, favoring the collinear antiferromagnetic order within each layer while allowing the two layers to form a noncollinear coplanar magnetic configuration. The self-consistent magnetic moments remain nearly collinear within each layer, deviating by less than $1^\circ$ from their respective antiferromagnetic axes (see SM~\cite{SM}).

CoPS$_3$ crystallizes in the space group $C2/m$ and hosts in-plane zigzag antiferromagnetic order~\cite{Wildes2017}. At $\theta=81.79^\circ$, corresponding to the smallest commensurate supercell, the twisted bilayer belongs to the SLPG $^{2}2$ with a layer-exchanging symmetry $\sop{C_{2+}^s}{C_{2y}}$ [Fig.~\ref{fig:material}(a)]. This symmetry requires $s_z(-k_x,k_y)=-s_z(k_x,k_y)$, allowing a leading $p_x$-wave harmonic. The calculated band structure and isoenergy contours exhibit the predicted $p_x$-wave spin polarization  [Figs.~\ref{fig:material}(c) and ~\ref{fig:material}(e)].

We next consider MnPSe$_3$, whose monolayer belongs to point group $D_{3d}$ and hosts in-plane N\'eel antiferromagnetic order on a honeycomb lattice~\cite{Wiedenmann1981,Calder2021}. At the largest commensurate angle $\theta=21.79^\circ$, the twisted bilayer preserves a layer-preserving threefold rotation $\sop{E^s}{C_{3z}}$ and a layer-exchanging twofold rotation $\sop{C_{2+}^s}{C_{2,110}}$, generating the SLPG $^{1}3^{2}2$ [Fig.~\ref{fig:material}(b)]. The calculated band structure exhibits odd-parity spin polarization [Fig.~\ref{fig:material}(d)], while $s_z(\bk)$ alternates in sign six times around $\Gamma$ on the isoenergy contours [Fig.~\ref{fig:material}(f)], consistent with the predicted $f$-wave symmetry.

\begin{figure}[t]
\centering
\includegraphics[width=0.95\columnwidth]{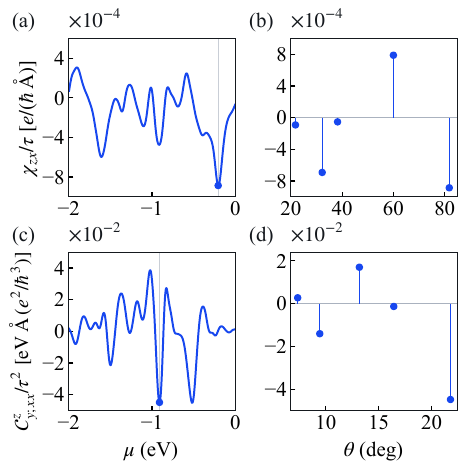}
\caption{Twist-angle and gate-voltage tunability of responses in odd-parity magnets. (a),(b) Edelstein coefficient $\chi_{zx}/\tau$ for $p$-wave twisted CoPS$_3$ bilayers. (c),(d) Second-order spin-current coefficient $\mathcal C_{y;xx}^z/\tau^2$ for $f$-wave twisted MnPSe$_3$ bilayers. The left column shows the dependence on chemical potential $\mu$ at $\theta=81.79^\circ$ of the smallest commensurate supercell in (a) and the largest commensurate angle $\theta=21.79^\circ$ in (c). The right column shows the twist-angle dependence at fixed $\mu\simeq-0.205$~eV in (b) and $\mu=-0.910$~eV in (d), with the dots in (a) and (c) marking the corresponding chemical potentials.}
\label{fig:material-response}
\end{figure}

\textit{Twist- and gate-tuned responses---}A key advantage of 2D vdW bilayers is their geometric and electrical tunability. Twisting modifies interlayer hybridization and the electronic band structure~\cite{Cao2018,Andrei2020,Barre2024}, while symmetric dual gating can tune the chemical potential $\mu$ without breaking the layer-exchanging symmetry~\cite{Zhang2009}. We investigate how these two degrees of freedom control the nonrelativistic spin responses of twisted odd-parity magnets using DFT-parametrized tight-binding models in MoireStudio~\cite{YuMoireStudio2026} (see SM~\cite{SM}).

A characteristic response of $p$-wave magnets is the nonrelativistic Edelstein effect~\cite{Edelstein1990,Gonzalez2024,Chakraborty2025,Alvarez2025}, i.e., an electric-field-induced spin accumulation, $\delta\mathcal S_\alpha=\sum_\beta\chi_{\alpha\beta}E_\beta$. In the constant relaxation-time approximation,
\begin{equation}
\chi_{\alpha\beta}=-e\tau\sum_n\int_{\rm BZ}\frac{d^2k}{(2\pi)^2}
 s_{n\alpha}(\bk)\,v_{n\beta}(\bk)\left(-\frac{\partial f}{\partial \varepsilon_n(\bk)}\right),
\label{eq:response}
\end{equation}
where $e>0$ is the elementary charge, $\tau$ is the relaxation time, $s_{n\alpha}=\langle S_\alpha\rangle_{n\bk}/\hbar$ is the dimensionless band spin expectation value, $\varepsilon_n(\bk)$ is the energy of the $n$th band at crystal momentum $\bk$, $v_{n\beta}=\hbar^{-1}\partial_{k_\beta}\varepsilon_n(\bk)$ is the band velocity, and $f$ is the Fermi-Dirac distribution. In twisted CoPS$_3$ bilayers, the layer-exchanging symmetry $\sop{C_{2+}^s}{C_{2y}}$ permits only $\chi_{zx}$ among the out-of-plane Edelstein components (see SM~\cite{SM}). Figure~\ref{fig:material-response}(a) shows the $\mu$ dependence of $\chi_{zx}$ at $\theta=81.79^\circ$ of the smallest commensurate supercell, whereas Fig.~\ref{fig:material-response}(b) shows $\chi_{zx}$ at five discrete commensurate twist angles ($\theta=21.79^\circ, 32.20^\circ, 38.21^\circ, 60.00^\circ$, and $81.79^\circ$) at a fixed chemical potential, corresponding to the negative peak in Fig.~\ref{fig:material-response}(a). Both $\mu$ and $\theta$ can tune the magnitude and reverse the sign of 
$\chi_{zx}$.

For $f$-wave magnets, $C_{3z}$ symmetry forbids the linear out-of-plane Edelstein response, while allowing a second-order spin current~\cite{YuTransport2026}, $\delta j_\alpha^z=\sum_{\beta\gamma}\mathcal C_{\alpha;\beta\gamma}^z E_\beta E_\gamma$. In the constant relaxation-time approximation,
\begin{equation}
\mathcal C_{\alpha;\beta\gamma}^z=-\frac{e^2\tau^2}{\hbar}\sum_n\!\int_{\rm BZ}\!\frac{d^2k}{(2\pi)^2}\partial_{k_\beta}J_{n\alpha}^z\,v_{n\gamma}\frac{\partial f}{\partial \varepsilon_n},
\label{eq:spincurrent}
\end{equation}
where $J_{n\alpha}^z=\langle\{\hat v_\alpha,\hat S_z\}\rangle_{n\bk}/(2\hbar)$ is the expectation value of the symmetrized spin-current operator, with spin expressed in units of $\hbar$. For twisted MnPSe$_3$ bilayers with SLPG $^{1}3^{2}2$, choosing $x$ along a layer-exchanging twofold axis yields a single independent component, $\mathcal C_{y;xx}^z=-\mathcal C_{y;yy}^z=\mathcal C_{x;xy}^z=\mathcal C_{x;yx}^z$ (see SM~\cite{SM}). For an in-plane electric field $\bm E=E(\cos\phi,\sin\phi)$, $(\delta j_x^z,\delta j_y^z)=\mathcal C_{y;xx}^z E^2(\sin 2\phi,\cos 2\phi)$, or equivalently $(\delta j_\parallel^z,\delta j_\perp^z)=\mathcal C_{y;xx}^z E^2(\sin 3\phi,\cos 3\phi)$ along $\hat{\bm e}_\parallel=(\cos\phi,\sin\phi)$ and $\hat{\bm e}_\perp=(-\sin\phi,\cos\phi)$; thus, rotating the field by $\Delta\phi$ rotates the spin-current direction by $-2\Delta\phi$ and produces a threefold angular periodicity in both longitudinal and transverse components. 
Figures~\ref{fig:material-response}(c) and \ref{fig:material-response}(d) show, for twisted MnPSe$_3$ bilayers, the dependence of $\mathcal C_{y;xx}^z$ on $\mu$ at the largest commensurate angle $\theta=21.79^\circ$ and on $\theta$ at five discrete commensurate twist angles ($\theta=7.34^\circ, 9.43^\circ, 13.17^\circ, 16.43^\circ$, and $21.79^\circ$) at $\mu=-0.910$~eV, respectively. At this chemical potential, $\mathcal C_{y;xx}^z$ is negative at $9.43^\circ$, positive at $13.17^\circ$, and negative again at $21.79^\circ$. 
These results demonstrate that both the magnitude and sign of the spin current can be controlled through twist engineering and electrostatic gating, highlighting the exceptional geometric and electrical tunability of twisted odd-parity magnets.

\textit{Conclusion and discussion---}We have established twisted antiferromagnetic vdW bilayers as a general and highly tunable platform for coplanar odd-parity magnetism. Our spin-group classification identifies the symmetry conditions governing the emergence of $p$- and $f$-wave spin polarization, while our tight-binding models reveal the essential role of interlayer hybridization. First-principles calculations predict these two forms of magnetism in twisted CoPS$_3$ and twisted MnPSe$_3$ bilayers, respectively. The associated Edelstein and second-order spin-current responses can be tuned in magnitude and reversed in sign through twist engineering and electrostatic control of the chemical potential.

Compared with bulk odd-parity magnets, twisted antiferromagnetic bilayers offer greater flexibility in engineering both the symmetry of spin polarization and the carrier density. The former can be controlled through the choice of constituent monolayers and stacking operations, including twisting, sliding, and layer flipping, while the latter can be tuned in situ via electrostatic gating. Both twist angle and gating enable control over the magnitude and sign of the associated spin responses. Since twisted magnetic bilayers with controlled twist angles have been experimentally realized~\cite{Song2021,Xu2022,Chen2026}, our approach offers a promising route to realizing odd-parity magnetism in a broad class of antiferromagnets. The predicted odd-parity out-of-plane spin polarization can be resolved by spin-resolved angle-resolved photoemission spectroscopy~\cite{Zhu2024,Cheng2026}, while electrical and optical probes~\cite{SongSwitch2025,Yamada2025} can access the associated Edelstein and nonlinear spin-current responses. By uniting material abundance with twist- and gate-tunable spin-charge conversion and nonlinear spin currents, twisted antiferromagnetic bilayers provide an ideal platform for exploring odd-parity magnetism and spintronics.

\textit{Note added.---}During the completion of this manuscript, we became aware of Ref.~\cite{Su2026}, which reports the reorientation of a  $p$-wave spin texture by an interlayer bias in a $21^\circ$-twisted NiPS$_3$ bilayer. Our work provides a general symmetry-based framework for engineering both $p$- and $f$-wave magnetism in twisted antiferromagnetic bilayers and demonstrates twist-angle and gate control over the magnitude and sign of the associated spin responses.

\begin{acknowledgments}
\textit{Acknowledgments.}---The work is supported by the NSF of China (Grant No.~12374055), the Science Fund for Creative Research Groups of NSFC (Grant No.~12321004), and the Fundamental Research Funds for the Central Universities (Grant No.~2026CX01001).
\end{acknowledgments}

\nocite{PAW1994,VASP1996,PBE1996,Dudarev1998,Gallego2016,Wannier90}
\bibliography{references}
\end{document}


\title{Supplemental Material for ``Twisted Antiferromagnetic Bilayers: An Ideal Platform for Odd-Parity Magnetism''}
\author{Yichen Liu$^{1}$}
\thanks{These authors contributed equally to this work.}
\author{Junxi Yu$^{1}$}
\thanks{These authors contributed equally to this work.}
\author{Cheng-Cheng Liu$^{1}$}
\email{ccliu@bit.edu.cn}
\affiliation{$^{1}$Centre for Quantum Physics, Key Laboratory of Advanced Optoelectronic Quantum Architecture and Measurement (MOE), School of Physics, Beijing Institute of Technology, Beijing 100081, China}

\maketitle

This Supplemental Material provides technical details and supporting data for the main text. In Sec.~\ref{sec:sym}, we present the spin-group symmetry analysis of twisted odd-parity magnets and derive the symmetry selection rules for the Edelstein and nonlinear spin-current responses. Section~\ref{sec:tb} constructs the tight-binding models for $p$- and $f$-wave twisted odd-parity magnets and clarifies the role of interlayer hybridization in generating out-of-plane spin polarization. Sections~\ref{sec:dft} and~\ref{sec:interlayer_check} provide the first-principles computational details and interlayer-coupling analysis for twisted CoPS$_3$ and twisted MnPSe$_3$ bilayers. Finally, Sec.~\ref{sec:transport} shows how the Edelstein response and second-order spin current vary with twist angle and chemical potential.

\section{Spin-group symmetry analysis}\label{sec:sym}

\subsection{Symmetries of a twisted bilayer}\label{subsec:twist_reduction}

In this subsection, we prove that at a generic twist angle all improper symmetries, such as spatial inversion $\mathcal{P}$, mirror reflections $M_v$ and $M_z$, and rotoinversions $S_{nz}$, are broken, whereas proper rotations inherited from the monolayer, such as $C_{nz}$ and $C_{2\parallel}$, are preserved.

We first set aside the N\'eel vectors and focus on how twisting affects spatial symmetries. Let $\mathcal L_t$ and $\mathcal L_b$ denote the atomic configurations of two identical monolayers in AA stacking, where $t$ and $b$ label the top and bottom layers, respectively. Each configuration specifies the three-dimensional positions and chemical species of all atoms. The two layers are related by the vertical translation $\bm t_z$, so the AA-stacked bilayer has the configuration
\begin{equation}
\mathcal L_0=\mathcal L_t\cup\mathcal L_b,\qquad \mathcal L_t=\bm t_z\mathcal L_b.
\label{eq:sm_AA_geometry}
\end{equation}
We keep the bottom layer fixed and rotate the top layer counterclockwise by an angle $\theta$ about the common $z$ axis through the twist center. The atomic configuration of the twisted bilayer is
\begin{equation}
\mathcal L_\theta=C_{\theta z}\mathcal L_t\cup\mathcal L_b.
\label{eq:sm_twisted_geometry}
\end{equation}
A spatial operation $G$ is a symmetry of the twisted bilayer if and only if it maps each atom onto an atom of the same species and leaves the entire configuration invariant, i.e.,
\begin{equation}
G\mathcal L_\theta=\mathcal L_\theta.
\label{eq:sm_geometry_symmetry}
\end{equation}

Taking the midplane between the two layers as $z=0$, any point-group operation of the bilayer either leaves $z$ unchanged ($z\to +z$, preserving each layer) or reverses it ($z\to -z$, exchanging the top and bottom layers), while acting in the $xy$ plane as either a two-dimensional rotation or a two-dimensional reflection. Combining these two choices partitions all candidate bilayer operations into four classes: layer-preserving improper operations (vertical mirrors $M_v$), layer-exchanging improper operations ($\mathcal{P}$, $M_z$, and $S_{nz}$), layer-preserving proper rotations ($C_{nz}$), and layer-exchanging proper rotations ($C_{2\parallel}$). Let $n_0\in\{1,2,3,4,6\}$ denote the highest-order out-of-plane proper rotational symmetry $C_{n_0 z}$ of the monolayer about the twist center.

\textit{Breaking of improper symmetries.}---A vertical mirror $M_v(\alpha)$ preserves each layer and acts in the $xy$ plane as a reflection about the axis at azimuth $\alpha$. Requiring the twisted bilayer to retain this mirror symmetry imposes two conditions:
\begin{equation}
M_v(\alpha)\mathcal L_b=\mathcal L_b,\qquad M_v(\alpha)C_{\theta z}\mathcal L_t=C_{\theta z}\mathcal L_t.
\label{eq:sm_Mv}
\end{equation}
The first condition makes $M_v(\alpha)$ a mirror symmetry of the bottom monolayer. Applying $C_{-\theta z}$ to both sides of the second condition shows that the unrotated top monolayer has the mirror symmetry $C_{-\theta z}M_v(\alpha)C_{\theta z}=M_v(\alpha-\theta)$. Since the two monolayers are identical and aligned before twisting, both mirrors belong to the same monolayer point group. Their product must therefore also be a monolayer symmetry:
\begin{equation}
M_v(\alpha)M_v(\alpha-\theta)=C_{2\theta z}.
\label{eq:sm_mirror_product}
\end{equation}

We next consider layer-exchanging improper operations, namely spatial inversion $\mathcal{P}$, horizontal mirror reflection $M_z$, and rotoinversions $S_{nz}=M_z C_{nz}$. Because they reverse $z\to -z$ while changing overall handedness, every such operation $G$ acts in the $xy$ plane as a proper two-dimensional rotation $R_\phi$ ($\phi=\pi$ for $\mathcal{P}$, $\phi=0$ for $M_z$, and $\phi=2\pi/n$ for $S_{nz}$). Since $G$ exchanges the two layers, Eq.~\eqref{eq:sm_geometry_symmetry} requires
\begin{equation}
G\mathcal L_b=C_{\theta z}\mathcal L_t,\qquad G C_{\theta z}\mathcal L_t=\mathcal L_b.
\label{eq:sm_G}
\end{equation}
The operation $G$ reverses the vertical translation, $G\bm t_z=\bm t_z^{-1}G$, and commutes with $C_{\theta z}$. Using Eq.~\eqref{eq:sm_AA_geometry} and the first relation in Eq.~\eqref{eq:sm_G}, we obtain $G\mathcal L_t=\bm t_z^{-1}G\mathcal L_b=\bm t_z^{-1}C_{\theta z}\mathcal L_t=C_{\theta z}\mathcal L_b$. The second relation in Eq.~\eqref{eq:sm_G} then gives
\begin{equation}
\mathcal L_b=G C_{\theta z}\mathcal L_t=C_{\theta z}G\mathcal L_t=C_{2\theta z}\mathcal L_b.
\label{eq:sm_G_product}
\end{equation}

Thus, both layer-preserving and layer-exchanging improper operations share the same necessary condition: they can survive only when $C_{2\theta z}$ is a monolayer symmetry, i.e., at discrete special twist angles
\begin{equation}
\theta = \frac{m\pi}{n_0} \qquad (m\in\mathbb{Z}).
\label{eq:sm_special_angles}
\end{equation}
For example, in a square lattice with vertical mirrors and a horizontal mirror plane ($n_0=4$), improper symmetries can persist only at multiples of $45^\circ$ (such as $\theta=45^\circ$, where $S_{8z}$ and shared vertical mirrors emerge, or $\theta=90^\circ$, where the lattice returns to untwisted alignment). For any generic twist angle $\theta\neq m\pi/n_0$, all improper symmetries ($M_v$, $\mathcal{P}$, $M_z$, and $S_{nz}$) are strictly broken.

\textit{Preservation of proper rotations $C_{nz}$ and $C_{2\parallel}$.}---A layer-preserving proper rotation $C_{nz}$ inherited from the monolayer keeps $z\to +z$ and rotates the $xy$ plane by $2\pi/n$. Before twisting, we have
\begin{equation}
C_{nz}\mathcal L_t=\mathcal L_t,\qquad C_{nz}\mathcal L_b=\mathcal L_b.
\label{eq:sm_Cnz}
\end{equation}
Since rotations about the common $z$ axis commute, the rotated top layer satisfies
\begin{equation}
C_{nz}C_{\theta z}\mathcal L_t=C_{\theta z}C_{nz}\mathcal L_t=C_{\theta z}\mathcal L_t.
\label{eq:sm_Cnz_comm}
\end{equation}
The bottom layer remains unchanged, so every monolayer $C_{nz}$ symmetry about the twist center survives.

Finally, the in-plane twofold rotation $C_{2\parallel}$ exchanges the two layers by reversing $z$ and acts in the $xy$ plane as a reflection about its rotation axis. Suppose the monolayer has an in-plane twofold axis at azimuth $\phi_0$ passing through the twist center. The corresponding twofold rotation about the axis in the bilayer midplane exchanges the two layers in AA stacking:
\begin{equation}
C_{2\parallel}(\phi_0)\mathcal L_b=\mathcal L_t,\qquad C_{2\parallel}(\phi_0)\mathcal L_t=\mathcal L_b.
\label{eq:sm_C2p}
\end{equation}
In the twisted bilayer, consider the twofold rotation about the axis at azimuth $\phi_0+\theta/2$. Because a two-dimensional reflection reverses the sense of rotation, we have the dihedral identity
\begin{equation}
C_{2\parallel}\!\left(\phi_0+\frac{\theta}{2}\right)=C_{\theta z} C_{2\parallel}(\phi_0)=C_{2\parallel}(\phi_0)C_{-\theta z}.
\label{eq:sm_dihedral}
\end{equation}
Applying the first product in Eq.~\eqref{eq:sm_dihedral} to the bottom layer and the second to the rotated top layer, we obtain from Eq.~\eqref{eq:sm_C2p}
\begin{equation}
C_{2\parallel}\!\left(\phi_0+\frac{\theta}{2}\right)\mathcal L_b=C_{\theta z}\mathcal L_t,\qquad C_{2\parallel}\!\left(\phi_0+\frac{\theta}{2}\right) C_{\theta z}\mathcal L_t=\mathcal L_b.
\label{eq:sm_C2p_comm}
\end{equation}
Thus, each in-plane twofold axis of the monolayer passing through the twist center survives in the twisted bilayer, rotated by $\theta/2$. If the monolayer lacks $C_{2\parallel}$, flipping the top layer upside down prior to twisting introduces the same layer-exchanging symmetry by construction. Consequently, at a generic twist angle $\theta\neq m\pi/n_0$, a directly twisted bilayer can belong only to the proper crystallographic point groups $C_n$ or $D_n$ ($n=1,2,3,4,6$), as stated in the main text.

\subsection{Spin layer point groups}\label{subsec:slpg_rules}

In this subsection, we determine the spin layer point groups (SLPGs) of directly twisted antiferromagnetic bilayers and classify the lowest-order odd-parity harmonics of $s_z(\bk)$ near $\Gamma$. We consider two collinear antiferromagnetic layers with nonparallel in-plane N\'eel vectors $\nvec_b$ and $\nvec_t$. In the nonrelativistic limit the spin operation accompanying a spatial rotation depends on how the rotation acts on the magnetic sublattices. For coplanar order with time-reversal-symmetric hopping, $\sop{C_{2z}^s\T}{E}$ reverses both $\bk$ and $s_z$, i.e., $s_z(-\bk)=-s_z(\bk)$.

A layer-preserving $C_{nz}$ either preserves the magnetic sublattices in each layer or exchanges them in both layers. The first case requires $E^s$. In the second case, the accompanying spin rotation must simultaneously reverse the nonparallel in-plane moments in both layers. The only such rotation is $C_{2z}^s$. Both $E^s$ and $C_{2z}^s$ leave $s_z$ invariant, so $s_z(C_{nz}\bk)=s_z(\bk)$. For even $n$ the bilayer also has $C_{2z}$. This rotation sends $\bk$ to $-\bk$ without changing $s_z$, so $s_z(\bk)=0$ and there is no out-of-plane spin polarization.

In the absence of $C_{2z}$, the only possible nontrivial rotation about $z$ is $C_{3z}$. Since $C_{3z}^3=E$, pairing $C_{3z}$ with $C_{2z}^s$ would imply that $\sop{C_{2z}^s}{C_{3z}}^3=\sop{C_{2z}^s}{E}$ is also a symmetry. This is impossible because $\sop{C_{2z}^s}{E}$ reverses every in-plane moment without moving any site. Thus $C_{3z}$ can only be paired with $E^s$, forming $\sop{E^s}{C_{3z}}$. The lowest-order odd terms near $\Gamma$ are $k_x$ and $k_y$. No linear combination of them is invariant under $C_{3z}$, whereas the two cubic harmonics in Table~I of the main text are both invariant.

A layer-exchanging $C_{2\parallel}$ further restricts the allowed terms. Since $C_{2\parallel}$ exchanges the two layers, the accompanying spin rotation must map $\nvec_b\to\pm\nvec_t$ and $\nvec_t\to\pm\nvec_b$, with the same sign in both mappings. Only the twofold spin rotations $C_{2\pm}^s$ about $\nvec_b\pm\nvec_t$, respectively, satisfy these conditions. Both reverse $s_z$. Taking $x$ along the spatial twofold axis, we find that $\sop{C_{2\pm}^s}{C_{2x}}$ enforces $s_z(k_x,-k_y)=-s_z(k_x,k_y)$. Only $k_y$ survives at first order, and only $k_y(3k_x^2-k_y^2)$ survives among the two cubic harmonics.

Table~\ref{tab:full_slpg} lists the 31 crystallographic layer point groups, distinguishing inequivalent orientations relative to the layer normal. We take the twist center to have the indicated monolayer symmetry. Of the ten resulting bilayer point groups, only $C_1$, $C_{2\parallel}$, $C_3$, and $D_3$ allow odd-parity spin polarization.

\begin{table*}[htbp]
\centering
\caption{\label{tab:full_slpg}
Crystallographic point groups, spin layer point groups, and lowest-order terms in $s_z(\bk)$ near $\Gamma$ for directly twisted bilayers. The subscripts $z$ and $\parallel$ specify the direction of the principal axis or, for a mirror, its normal. The spin layer point groups (SLPGs) that allow odd-parity spin polarization are given in the notation of Table~I of the main text. A dash denotes a bilayer in which $C_{2z}$ forbids this polarization. For $C_{2\parallel}$ and $D_3$, $x$ lies along a layer-exchanging twofold axis.}
\small
\begin{ruledtabular}
\begin{tabular}{@{}llll@{}}
Monolayer point group & Bilayer point group & SLPG & Lowest-order $s_z(\bk)$ \\
\colrule
$C_1,\, C_i,\, C_{s,z},\, C_{s,\parallel}$ & $C_1$ & $^{1}1$ & $k_x,\, k_y$ ($p$-wave) \\
$C_{2\parallel},\, C_{2h,\parallel},\, C_{2v,\parallel}$ & $C_{2\parallel}$ & $^{2}2$ & $k_y$ ($p$-wave) \\
$C_3,\, S_6,\, C_{3v},\, C_{3h}$ & $C_3$ & $^{1}3$ & $k_x(k_x^2-3k_y^2),\, k_y(3k_x^2-k_y^2)$ ($f$-wave) \\
$D_3,\, D_{3d},\, D_{3h}$ & $D_3$ & $^{1}3^{2}2$ & $k_y(3k_x^2-k_y^2)$ ($f$-wave) \\
\colrule
$C_{2z},\, C_{2h,z},\, C_{2v,z},\, S_4$ & $C_{2z}$ & --- & $0$ \\
$D_2,\, D_{2h},\, D_{2d}$ & $D_2$ & --- & $0$ \\
$C_4,\, C_{4h},\, C_{4v}$ & $C_4$ & --- & $0$ \\
$D_4,\, D_{4h}$ & $D_4$ & --- & $0$ \\
$C_6,\, C_{6h},\, C_{6v}$ & $C_6$ & --- & $0$ \\
$D_6,\, D_{6h}$ & $D_6$ & --- & $0$ \\
\end{tabular}
\end{ruledtabular}
\end{table*}
\FloatBarrier

\subsection{Interlayer sliding and layer flipping}\label{subsec:sliding}

\begin{figure}[htbp]
\centering
\addtolength{\abovecaptionskip}{-10pt}
\includegraphics{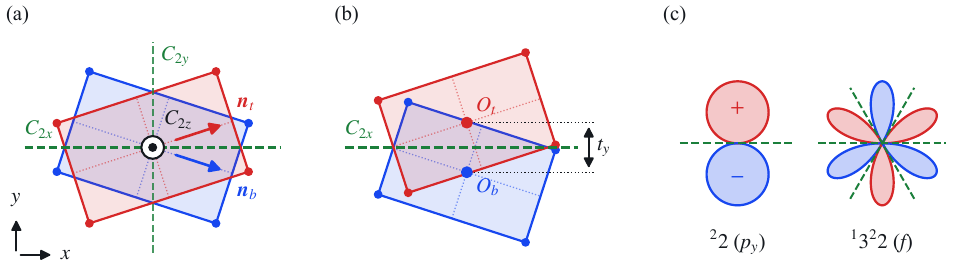}
\caption{\label{fig:sm_sliding}
Symmetry of a twisted bilayer under interlayer sliding. (a) The bottom (blue) and top (red) layers share a $C_{2z}$ axis, which forbids odd-parity spin polarization. (b) A relative shift $t_y$ along $y$ displaces the monolayer centers $O_b$ and $O_t$, breaking $C_{2z}$ while preserving the layer-exchanging $C_{2x}$. (c) Positive (red) and negative (blue) $s_z$ for $p_y$- and $f$-wave spin polarization. Green dashed lines mark the directions of zero out-of-plane spin polarization fixed by the layer-exchanging axes.}
\end{figure}

In this subsection, we show how interlayer sliding breaks even-fold rotational symmetries to unlock odd-parity spin polarization and how layer flipping introduces a layer-exchanging twofold rotation that enforces zero out-of-plane spin polarization along the rotation axis. A relative lateral shift breaks $C_{2z}$ if the two layers no longer share a twofold rotation center [Figs.~\ref{fig:sm_sliding}(a) and~\ref{fig:sm_sliding}(b)]. A generic shift also removes the other rotations, allowing both $p_x$ and $p_y$ terms in $s_z(\bk)$. Thus, even monolayers with $C_{2z}$ symmetry can yield $p$-wave spin polarization through interlayer sliding.

A shift perpendicular to a layer-exchanging twofold axis can preserve that rotation. In Fig.~\ref{fig:sm_sliding}(b), after a relative shift $t_y$ along $y$, the layer centers $O_b$ and $O_t$ have the same $x$ coordinate and opposite $y$ and $z$ coordinates relative to their midpoint, so $C_{2x}$ about the axis through this midpoint still exchanges the layers. The remaining SLPG is $^{2}2$, allowing the $p_y$-wave spin polarization in Figs.~2(c) and 2(e) of the main text.

Even when the monolayer has no in-plane twofold axis, flipping one copy about an in-plane axis before twisting produces a layer-exchanging twofold rotation. The SLPG then changes from $^{1}1$ to $^{2}2$ or from $^{1}3$ to $^{1}3^{2}2$. Along the exchange axis, the momentum is unchanged whereas $s_z$ reverses sign. The out-of-plane spin polarization must therefore vanish along this axis and, in $D_3$, along the two other axes related by $C_{3z}$ [Fig.~\ref{fig:sm_sliding}(c)].

\subsection{Combined time reversal and translation}\label{subsec:Ttau}

In this subsection, we show that an additional combined time-reversal and translation symmetry $\T\bm\tau$ eliminates all in-plane spin components while leaving the classification of $s_z(\bk)$ unchanged. Under the spin-only symmetry $\sop{C_{2z}^s\T}{E}$, both $\T$ and $C_{2z}^s$ reverse the in-plane spin $\bm{s}_{\parallel}=(s_x,s_y)$, so $\bm{s}_{\parallel}(-\bk)=\bm{s}_{\parallel}(\bk)$. A translation $\bm\tau$ can exchange opposite-spin sublattices simultaneously in both layers, as in the centered square model below. In this case $\T\bm\tau$ reverses $\bk$ and all spin components, requiring $\bm{s}_{\parallel}(-\bk)=-\bm{s}_{\parallel}(\bk)$. Together, these two constraints force $\bm{s}_{\parallel}(\bk)=0$. Equivalently, the product $\sop{C_{2z}^s}{\bm\tau}$ leaves $\bk$ fixed but reverses $\bm{s}_{\parallel}$. The two antiunitary symmetries impose the same condition on the out-of-plane spin, $s_z(-\bk)=-s_z(\bk)$, so the classification in Table~\ref{tab:full_slpg} remains unchanged and complete.

\subsection{Selection rules for responses}\label{subsec:response_rules}

We derive the selection rules for the two responses in Fig.~4 of the main text. In the constant relaxation-time approximation, the Edelstein response to a uniform in-plane dc field is $\delta\mathcal S_\alpha=\sum_\beta\chi_{\alpha\beta}E_\beta$, where
\begin{equation}
\chi_{\alpha\beta}=-e\tau\sum_n\int_{\rm BZ}\frac{d^2k}{(2\pi)^2}\,s_{n\alpha}(\bk)\,v_{n\beta}(\bk)\left(-\frac{\partial f}{\partial \varepsilon_n(\bk)}\right).
\label{eq:slpg_edelstein}
\end{equation}
The second-order intraband spin current with spin polarization along $z$ is $\delta j_\alpha^z=\sum_{\beta\gamma}\mathcal C_{\alpha;\beta\gamma}^z E_\beta E_\gamma$, where
\begin{equation}
\mathcal C_{\alpha;\beta\gamma}^z=-\frac{e^2\tau^2}{\hbar}\sum_n\int_{\rm BZ}\frac{d^2k}{(2\pi)^2}\,\bigl(\partial_{k_\beta}J_{n\alpha}^z\bigr)v_{n\gamma}\frac{\partial f}{\partial \varepsilon_n}.
\label{eq:slpg_current}
\end{equation}
Here $e>0$ is the elementary charge (so the electron charge is $-e$), $\tau$ is the relaxation time, $\varepsilon_n(\bk)$ is the energy of the $n$th band at crystal momentum $\bk$, and $f$ is the Fermi--Dirac distribution. We use $s_{n\alpha}=\langle\hat S_\alpha\rangle_{n\bk}/\hbar$, $v_{n\alpha}=\langle\hat v_\alpha\rangle_{n\bk}=\hbar^{-1}\partial_{k_\alpha}\varepsilon_n(\bk)$, and $J_{n\alpha}^z=\langle\hat J_\alpha^z\rangle_{n\bk}$, where $\hat J_\alpha^z=\{\hat v_\alpha,\hat S_z\}/(2\hbar)$.

\textit{Spin-only symmetry.}---Under time reversal $\T$, both $\hat{\bm S}$ and $\hat v_\alpha$ reverse sign, whereas $\hat J_\alpha^z$ remains invariant. Under the spin rotation $C_{2z}^s$, $\hat S_x$ and $\hat S_y$ reverse sign, whereas $\hat S_z$, $\hat v_\alpha$, and $\hat J_\alpha^z$ remain invariant. Consequently, under the spin-only symmetry $\sop{C_{2z}^s\T}{E}$, we have
\begin{equation}
s_{nz}(-\bk)=-s_{nz}(\bk),\qquad v_{n\alpha}(-\bk)=-v_{n\alpha}(\bk),\qquad J_{n\alpha}^z(-\bk)=J_{n\alpha}^z(\bk).
\label{eq:spin_only_response}
\end{equation}
The in-plane spin $\bm s_{n\parallel}$ is even in $\bk$, while Eq.~\eqref{eq:spin_only_response} implies that $\partial_{k_\beta}J_{n\alpha}^z$ is odd. Since $\partial f/\partial \varepsilon_n$ is even, both $s_{nz}v_{n\beta}$ in Eq.~\eqref{eq:slpg_edelstein} and $(\partial_{k_\beta}J_{n\alpha}^z)v_{n\gamma}$ in Eq.~\eqref{eq:slpg_current} give even integrands. By contrast, the integrands for the linear in-plane spin density and the linear $z$-polarized spin current are proportional to $\bm s_{n\parallel}v_{n\beta}$ and $J_{n\alpha}^z v_{n\beta}$, respectively. Both are odd and integrate to zero.

\textit{Spin layer point group constraints.}---To determine which components survive the spatial symmetries, we write $\delta\mathcal S_z=\bm\chi_z\bm E$ with $\bm\chi_z=(\chi_{zx},\chi_{zy})$ and express the second-order spin current as
\begin{equation}
\begin{pmatrix}\delta j_x^z\\ \delta j_y^z\end{pmatrix}
=\begin{pmatrix}\mathcal C_{x;xx}^z&\mathcal C_{x;yy}^z&\mathcal C_{x;xy}^z\\ \mathcal C_{y;xx}^z&\mathcal C_{y;yy}^z&\mathcal C_{y;xy}^z\end{pmatrix}
\begin{pmatrix}E_x^2\\E_y^2\\2E_xE_y\end{pmatrix}.
\label{eq:current_matrix}
\end{equation}
We denote the $2\times3$ response matrix in Eq.~\eqref{eq:current_matrix} by $\mathcal C^z$. Only the part symmetric in the two field indices contributes, so we take $\mathcal C^z_{\alpha;xy}=\mathcal C^z_{\alpha;yx}$.

For a spatial operation $h$ of the bilayer point group $G$, we denote its matrix representations in the bases $(x,y)^T$ and $(x^2,y^2,2xy)^T$ by $D^{(1)}(h)$ and $D^{(2)}(h)$, respectively. The field $\bm E$ transforms with $D^{(1)}(h)$ and the field products in Eq.~\eqref{eq:current_matrix} with $D^{(2)}(h)$. Under the unitary symmetry $\sop{U^s}{h}$, the out-of-plane spin density acquires a factor $U^s_{zz}$, equal to $+1$ for a layer-preserving rotation and $-1$ for a layer-exchanging rotation. The spin current acquires the same factor, but its flow direction also transforms with $D^{(1)}(h)$. Projecting arbitrary response tensors onto the components allowed by symmetry gives
\begin{equation}
\mathcal P_G\bm\chi_z=\frac{1}{|G|}\sum_{h\in G}U^s_{zz}\,\bm\chi_z[D^{(1)}(h)]^{-1},\qquad
\mathcal P_G\mathcal C^z=\frac{1}{|G|}\sum_{h\in G}U^s_{zz}\,D^{(1)}(h)\mathcal C^z[D^{(2)}(h)]^{-1}.
\label{eq:resp_projection}
\end{equation}
In both sums, $U^s$ is the spin rotation paired with $h$, and the inverse matrices act on the field indices. Any element of $G$ permutes the terms in each sum, so the projected tensors are invariant. Conversely, for an invariant tensor, every term equals the tensor itself. Equation~\eqref{eq:resp_projection} thus gives all allowed forms of $\bm\chi_z$ and $\mathcal C^z$ for the four SLPGs listed in Table~\ref{tab:full_slpg}.

\textit{The $p$-wave groups.}---For $C_1$ (SLPG $^{1}1$), only the identity enters Eq.~\eqref{eq:resp_projection}. Both components of $\bm\chi_z$ and all six entries of $\mathcal C^z$ in Eq.~\eqref{eq:current_matrix} are independent.

For $C_{2\parallel}$ (SLPG $^{2}2$), we take $x$ along the layer-exchanging twofold axis. The operation $\sop{C_{2\pm}^s}{C_{2x}}$ reverses $s_z$ and maps $(x,y)$ to $(x,-y)$, giving
\begin{equation}
D^{(1)}(C_{2x})=\begin{pmatrix}1&0\\0&-1\end{pmatrix},\qquad
D^{(2)}(C_{2x})=\begin{pmatrix}1&0&0\\0&1&0\\0&0&-1\end{pmatrix}.
\label{eq:twofold_rep}
\end{equation}
Substituting Eq.~\eqref{eq:twofold_rep} and $U^s_{zz}=-1$ for $C_{2x}$ into Eq.~\eqref{eq:resp_projection} gives
\begin{equation}
\bm\chi_z=(0,\chi_{zy}),\qquad
\mathcal C^z=\begin{pmatrix}0&0&\mathcal C^z_{x;xy}\\ \mathcal C^z_{y;xx}&\mathcal C^z_{y;yy}&0\end{pmatrix}.
\label{eq:response_twofold}
\end{equation}
Only $E_y$ can induce a linear out-of-plane spin accumulation. The three allowed quadratic coefficients each have an odd number of $y$ indices.

\textit{The $f$-wave groups.}---For $C_3$ (SLPG $^{1}3$), the generator $\sop{E^s}{C_{3z}}$ leaves $s_z$ unchanged. The two representations of a counterclockwise rotation by $120^\circ$ are
\begin{equation}
D^{(1)}(C_{3z})=\frac12\begin{pmatrix}-1&-\sqrt3\\ \sqrt3&-1\end{pmatrix},\qquad
D^{(2)}(C_{3z})=\frac14\begin{pmatrix}1&3&\sqrt3\\3&1&-\sqrt3\\-2\sqrt3&2\sqrt3&-2\end{pmatrix}.
\label{eq:threefold_rep}
\end{equation}
Since $C_{3z}^2=C_{3z}^{-1}$, the matrices for $C_{3z}^2$ are the inverses of those in Eq.~\eqref{eq:threefold_rep}. The three matrices $D^{(1)}(E)$, $D^{(1)}(C_{3z})$, and $D^{(1)}(C_{3z}^2)$ sum to zero, so the projection of $\bm\chi_z$ vanishes. For the spin current, $D^{(1)}(h)$ and $[D^{(2)}(h)]^{-1}$ act on opposite sides of $\mathcal C^z$. Evaluating Eq.~\eqref{eq:resp_projection} for the three rotations gives
\begin{equation}
\bm\chi_z=(0,0),\qquad
\mathcal C^z=\begin{pmatrix}\mathcal C^z_{x;xx}&-\mathcal C^z_{x;xx}&\mathcal C^z_{y;xx}\\ \mathcal C^z_{y;xx}&-\mathcal C^z_{y;xx}&-\mathcal C^z_{x;xx}\end{pmatrix}.
\label{eq:resp_c3_allowed}
\end{equation}
For a field along $x$, the two independent coefficients $\mathcal C^z_{x;xx}$ and $\mathcal C^z_{y;xx}$ describe the longitudinal and transverse spin currents, respectively.

For $D_3$ (SLPG $^{1}3^{2}2$), we take $x$ along a layer-exchanging twofold axis. The three additional operations are $C_{2x}h$ with $h\in C_3$, so Eq.~\eqref{eq:resp_projection} gives $\mathcal P_{D_3}=\mathcal P_{C_{2x}}\mathcal P_{C_3}$. The twofold projection in Eq.~\eqref{eq:response_twofold} eliminates $\mathcal C^z_{x;xx}$ from Eq.~\eqref{eq:resp_c3_allowed}, leaving a single independent coefficient:
\begin{equation}
\bm\chi_z=(0,0),\qquad
\mathcal C^z=\mathcal C^z_{y;xx}\begin{pmatrix}0&0&1\\1&-1&0\end{pmatrix},\qquad
\begin{pmatrix}\delta j_x^z\\\delta j_y^z\end{pmatrix}=\mathcal C^z_{y;xx}\begin{pmatrix}2E_xE_y\\ E_x^2-E_y^2\end{pmatrix}.
\label{eq:current_d3}
\end{equation}
For an in-plane electric field $\bm E=E(\cos\phi,\sin\phi)$, substituting $E_x=E\cos\phi$ and $E_y=E\sin\phi$ into Eq.~\eqref{eq:current_d3} yields
\begin{equation}
\begin{pmatrix}\delta j_x^z\\\delta j_y^z\end{pmatrix}
=\mathcal C^z_{y;xx}E^2\begin{pmatrix}\cos(\pi/2-2\phi)\\ \sin(\pi/2-2\phi)\end{pmatrix},\qquad
\begin{pmatrix}\delta j_\parallel^z\\\delta j_\perp^z\end{pmatrix}
=\mathcal C^z_{y;xx}E^2\begin{pmatrix}\sin 3\phi\\ \cos 3\phi\end{pmatrix},
\label{eq:current_d3_angle}
\end{equation}
where $\delta j_\parallel^z=\delta\bm j^z\cdot\hat{\bm e}_\parallel$ and $\delta j_\perp^z=\delta\bm j^z\cdot\hat{\bm e}_\perp$ are the longitudinal and transverse components along $\hat{\bm e}_\parallel=(\cos\phi,\sin\phi)$ and $\hat{\bm e}_\perp=(-\sin\phi,\cos\phi)$, respectively. Writing $(\sin 2\phi,\cos 2\phi)$ as $[\cos(\pi/2-2\phi),\sin(\pi/2-2\phi)]$ makes it explicit that the spin-current direction lies at azimuth $\pi/2-2\phi$ and rotates through $-2\Delta\phi$ when $\bm E$ rotates through $\Delta\phi$, while both $\delta j_\parallel^z$ and $\delta j_\perp^z$ oscillate with a threefold ($3\phi$) angular period.
For a field along $x$, Eq.~\eqref{eq:current_d3} allows only a transverse spin current along $y$. Rotating the field from $x$ to $y$ reverses this current and makes it longitudinal.

\section{Tight-binding models for twisted bilayers}\label{sec:tb}

We use two tight-binding models to examine how interlayer hybridization generates $p$- and $f$-wave spin polarization in twisted antiferromagnetic bilayers.

To accommodate antiparallel moments in a collinear antiferromagnetic monolayer, we consider the simplest magnetic unit cell with two sublattices, $A$ and $B$. With one orbital per site, the two sublattices and two spin states give a four-band model for each layer. We retain only nearest-neighbor intralayer hopping between $A$ and $B$, with amplitude $-t$ ($t>0$). We represent the local moments in layer $\ell$ by a staggered Zeeman term $JM_\ell=J\tau_z\otimes(\nvec_\ell\cdot\bm\sigma)$, where the Pauli matrices $\tau_i$ and $\sigma_i$ act on the sublattice and spin degrees of freedom, respectively. We set $J=0.5t$. The unit N\'eel vector $\nvec_\ell$ lies in the layer plane, perpendicular to the $z$ axis.

\subsection{Role of interlayer coupling}\label{subsec:tb_controls}

We rotate the lattice and N\'eel vector of each layer $\ell$ by $\phi_\ell$ about $z$, so that the relative twist angle is $\theta=\phi_t-\phi_b$. In the layer basis $(t,b)$, the bilayer Hamiltonian is
\begin{equation}
H(\bk)=\begin{pmatrix}h_t[R(-\phi_t)\bk]&T\\T^\dagger&h_b[R(-\phi_b)\bk]\end{pmatrix},\qquad
h_\ell(\bk)=h_0(\bk)+JM_\ell.
\label{eq:bilayer_hopping}
\end{equation}
Here $h_0$ is the spin-independent part of the monolayer Hamiltonian and $T$ describes interlayer hopping. The diagonal blocks in Eq.~\eqref{eq:bilayer_hopping} contain the monolayer bands folded into the common Brillouin zone. For each bilayer momentum $\bk$, we evaluate $h_\ell$ at $R(-\phi_\ell)(\bk+\bm G)$, where $\bm G$ runs over the supercell reciprocal vectors inequivalent modulo the reciprocal lattice of layer $\ell$. The rotation $R(-\phi_\ell)$ expresses each momentum in the axes of that layer.

Motivated by the DFT fits for twisted CoPS$_3$ and MnPSe$_3$ bilayers (Sec.~\ref{sec:interlayer_check}), we express the hopping from a bottom-layer orbital $j$ to a top-layer orbital $i$ as a linear combination of the spin identity $I$, the local spin matrices $M_i$ and $M_j$, and their ordered product. For a nonzero spin-independent hopping amplitude $t_{ij}$, we write
\begin{equation}
T_{ij}=t_{ij}\bigl(I+\eta_{t,ij}M_i+\eta_{b,ij}M_j+\lambda_{ij}M_iM_j\bigr),
\label{eq:T_general}
\end{equation}
where $\lambda_{ij}$ need not equal $\eta_{t,ij}\eta_{b,ij}$. In both minimal models, $M_i$ and $M_j$ are the local blocks of $M_t$ and $M_b$, respectively. We take $\eta_{t,ij}=\eta_t$, $\eta_{b,ij}=\eta_b$, and $\lambda_{ij}=\eta_t\eta_b$. With $(T_0)_{ij}=t_{ij}I$, the interlayer hopping factorizes as
\begin{equation}
T=(I+\eta_t M_t)\,T_0\,(I+\eta_b M_b).
\label{eq:T_factorized}
\end{equation}

For $T=0$, the two layers are decoupled. Each monolayer Hamiltonian satisfies $[h_\ell,\nvec_\ell\cdot\bm\sigma]=0$, so its eigenstates can be chosen as eigenstates of $\nvec_\ell\cdot\bm\sigma$ with eigenvalues $\pm1$. In this basis, $\langle\hat{\bm S}\rangle/\hbar=\pm\nvec_\ell/2$. All spin components perpendicular to $\nvec_\ell$ vanish, including $s_z$ because both N\'eel vectors lie in the plane.

Setting $\eta_t=\eta_b=0$ in Eq.~\eqref{eq:T_factorized} gives $T=T_0$. This spin-independent hopping conserves spin in a common spin basis but hybridizes states from the two layers. The hybridized eigenstates have weight in both layers. Since the two N\'eel vectors are nonparallel, the exchange field in either layer does not commute with the spin projection along the N\'eel vector of the other layer. The bilayer Hamiltonian therefore conserves neither spin projection. Thus spin-independent hopping alone can give rise to an out-of-plane spin polarization. The coplanar order preserves $\sop{C_{2z}^s\T}{E}$, which requires $s_z(-\bk)=-s_z(\bk)$.

In the two-center approximation~\cite{MoonKoshino2012}, the spin-independent hopping $T_0$ between opposite layers is $0.2t\exp[-4(\rho/a)^2]$ for an in-plane separation $\rho\leq2.5a$ and zero otherwise. It falls to $1/e$ of its maximum at $\rho=0.5a$. For each lattice we compare three cases: decoupled layers ($T=0$), spin-independent hopping ($T=T_0$), and spin-dependent hopping with $\eta_t=\eta_b=0.1$.

\subsection{Centered square lattice}\label{subsec:square}

\begin{figure}[htbp]
\centering
\addtolength{\abovecaptionskip}{-10pt}
\includegraphics{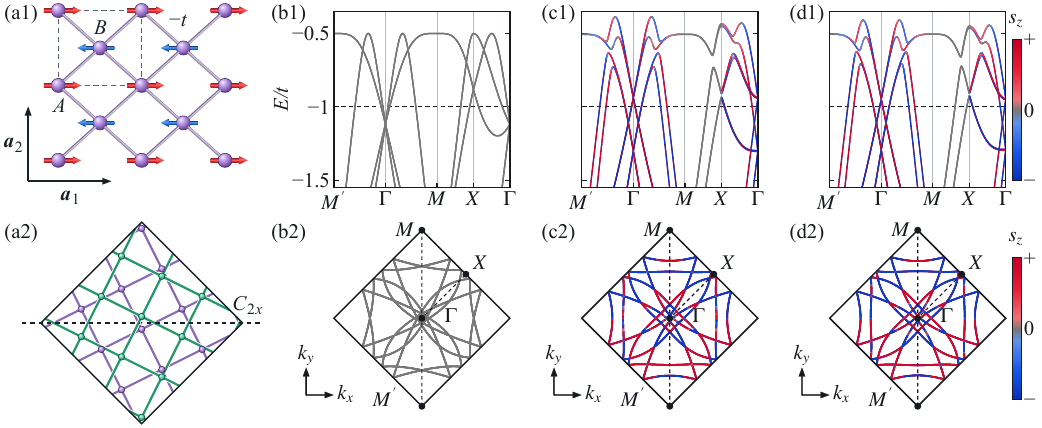}
\caption{\label{fig:square_controls}
Twisted centered square bilayer with $p_y$-wave spin polarization. (a1) Monolayer magnetic cell (dashed outline). Red and blue arrows show the moments on $A$ and $B$, respectively. Links denote nearest-neighbor hopping $-t$. (a2) View along $z$ of one magnetic supercell (solid outline) at $\theta=36.87^\circ$ with a relative shift of $0.2a$ along $y$. The bottom and top layers are shown in purple and green, respectively, with the moments omitted. The twist center (black dot) lies midway between the two displaced $A$ sites. The dashed line marks the layer-exchanging axis $C_{2x}$. (b1)--(d1) Bands and (b2)--(d2) isoenergy surfaces at $\mu/t=-1.0$. From left to right, the layers are decoupled ($T=0$), coupled by $T_0$ alone, or coupled by the full $T$ ($\eta_t=\eta_b=0.1$). In these panels the dashed lines mark $\mu$ above and the band path below. The linear scale for $s_z=\langle S_z\rangle/\hbar$ runs from $-1/2$ (blue) to $1/2$ (red).}
\end{figure}

For the centered square lattice, the magnetic unit cell has side $a$ and primitive vectors $\bm a_1=a(1,0)$ and $\bm a_2=a(0,1)$. The $A$ and $B$ sites occupy the corners and the center of the magnetic unit cell, respectively [Fig.~\ref{fig:square_controls}(a1)]. The monolayer Hamiltonian can be written as
\begin{equation}
h_\ell(\bk)=-4t\cos\frac{k_xa}{2}\cos\frac{k_ya}{2}\left[\cos\frac{(k_x+k_y)a}{2}\,\tau_x+\sin\frac{(k_x+k_y)a}{2}\,\tau_y\right]\sigma_0+J\tau_z\otimes(\nvec_\ell\cdot\bm\sigma).
\label{eq:mono_square}
\end{equation}
Here $\sigma_0$ is the spin identity. The spin-degenerate bands have energies $\pm\sqrt{J^2+16t^2\cos^2(k_xa/2)\cos^2(k_ya/2)}$.

We initially set $\nvec_t=\nvec_b=\bm a_1/a$. Keeping the bottom layer fixed, we rotate the top layer and its N\'eel vector counterclockwise about a common $A$ site by $\theta=36.87^\circ$ ($\tan\theta=3/4$), the twist angle corresponding to the smallest commensurate supercell. Equivalently, in the rotated frame with $x$ along $\nvec_t+\nvec_b$, the two layers are oriented at $\phi_b=-\theta/2$ and $\phi_t=\theta/2$. In the respective layer bases, the two common translations are $\bm a_1+2\bm a_2$ and $-2\bm a_1+\bm a_2$ in the bottom layer, and $2\bm a_1+\bm a_2$ and $-\bm a_1+2\bm a_2$ in the top layer. The common cell contains five magnetic cells per layer, giving 20 sites and 40 bands. Each layer contributes five folded momenta at each $\bk$.

We displace the two layers by $-0.1a$ and $+0.1a$ along $y$, respectively [Fig.~\ref{fig:square_controls}(a2)]. This shift removes the common fourfold and twofold axes normal to the layers but preserves the twofold axis along $x$. The remaining $C_{2x}$ exchanges the layers. Its spin partner $C_{2x}^s$ interchanges $\nvec_b$ and $\nvec_t$. The generator $\sop{C_{2x}^s}{C_{2x}}$ of the SLPG $^{2}2$ thus makes $s_z$ odd in $k_y$. Half the difference of the two supercell translations, $\bm\tau=(\sqrt{10}a/2,0)$, interchanges $A$ and $B$ in both layers. The symmetry $\T\bm\tau$ discussed in Sec.~\ref{subsec:Ttau} therefore forbids the in-plane spin components.

For interlayer hopping $T=0$, the bands remain spin degenerate, and neither the bands nor the isoenergy surfaces show any out-of-plane spin polarization [Fig.~\ref{fig:square_controls}(b1),(b2)].

Spin-independent interlayer hopping $T_0$ splits the bands and induces out-of-plane spin polarization [Fig.~\ref{fig:square_controls}(c1)]. On the isoenergy surfaces, the out-of-plane spin polarization satisfies $s_z(k_x,-k_y)=-s_z(k_x,k_y)$, as predicted by $\sop{C_{2x}^s}{C_{2x}}$, exhibiting a $p_y$-wave pattern [Fig.~\ref{fig:square_controls}(c2)]. Including the spin-dependent hopping modifies the band splitting [Fig.~\ref{fig:square_controls}(d1)] but preserves the $p_y$-wave spin polarization [Fig.~\ref{fig:square_controls}(d2)].

\FloatBarrier
\subsection{Honeycomb lattice}\label{subsec:honeycomb}

\begin{figure}[htbp]
\centering
\addtolength{\abovecaptionskip}{-10pt}
\includegraphics{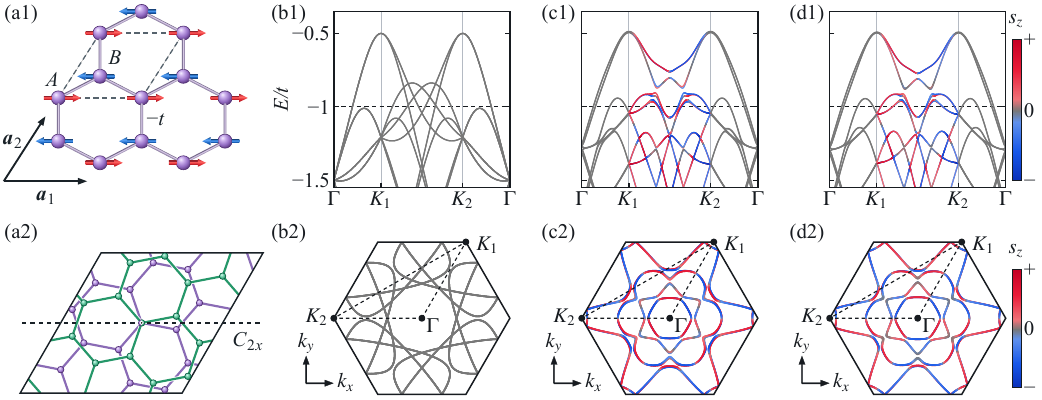}
\caption{\label{fig:honeycomb_controls}
Twisted honeycomb bilayer with $f$-wave spin polarization. (a1) Monolayer magnetic cell (dashed outline). Red and blue arrows show the moments on $A$ and $B$, respectively. Links denote nearest-neighbor hopping $-t$. (a2) View along $z$ of one magnetic supercell (solid outline) at the largest commensurate angle $\theta=21.79^\circ$ without a relative shift. The bottom and top layers are shown in purple and green, respectively, with the moments omitted. The two-color circle at the twist center (black dot) marks two $A$ sites that coincide in projection. The layer-exchanging axis $C_{2x}$ (dashed line) runs along the first supercell vector. (b1)--(d1) Bands and (b2)--(d2) isoenergy surfaces at $\mu/t=-1.0$. Dashed lines mark $\mu$ in the upper row and the band path in the lower row. (b1),(b2) For decoupled layers ($T=0$), the bands are spin degenerate and $s_z=0$. (c1),(c2) Spin-independent interlayer hopping $T_0$ alone splits the bands along $K_1$--$K_2$ and produces $f$-wave spin polarization, with $s_z$ changing sign every $60^\circ$ on the innermost isoenergy contour around $\Gamma$. (d1),(d2) Including spin-dependent hopping ($\eta_t=\eta_b=0.1$) changes the magnitude of the splitting but preserves the $f$-wave pattern. The nonlinear color scale for $s_z=\langle S_z\rangle/\hbar$ runs from $-1/2$ (blue) to $1/2$ (red).}
\end{figure}

For the honeycomb lattice, the primitive vectors are $\bm a_1=a(1,0)$ and $\bm a_2=a(1/2,\sqrt{3}/2)$. The $A$ and $B$ sites lie at $0$ and $(\bm a_1+\bm a_2)/3$, respectively [Fig.~\ref{fig:honeycomb_controls}(a1)]. The monolayer Hamiltonian can be written as
\begin{equation}
h_\ell(\bk)=-t\bigl\{[1+\cos(\bk\cdot\bm a_1)+\cos(\bk\cdot\bm a_2)]\tau_x+[\sin(\bk\cdot\bm a_1)+\sin(\bk\cdot\bm a_2)]\tau_y\bigr\}\sigma_0+J\tau_z\otimes(\nvec_\ell\cdot\bm\sigma).
\label{eq:mono_honeycomb}
\end{equation}
The spin-degenerate bands have energies $\pm\sqrt{J^2+t^2|1+e^{-i\bk\cdot\bm a_1}+e^{-i\bk\cdot\bm a_2}|^2}$.

We initially set $\nvec_t=\nvec_b=\bm a_1/a$. Keeping the bottom layer fixed ($\phi_b=0$), we rotate the top layer and its N\'eel vector counterclockwise about a common $A$ site by the largest commensurate twist angle considered here, $\phi_t=\theta=21.79^\circ$ ($\cos\theta=13/14$), without any relative shift [Fig.~\ref{fig:honeycomb_controls}(a2)]. The bottom-layer vectors $\bm a_1+2\bm a_2$ and $-2\bm a_1+3\bm a_2$ coincide with the rotated vectors $2\bm a_1+\bm a_2$ and $-\bm a_1+3\bm a_2$ of the top layer. The common cell contains seven primitive cells per layer, giving 28 sites and 56 bands.

Twisting about $A$ preserves $C_{3z}$ but not the sixfold rotation about a hexagon center. The bilayer has three layer-exchanging twofold axes, one of which lies along $x$ [Fig.~\ref{fig:honeycomb_controls}(a2)]. The spin rotation $C_{2+}^s$ paired with $C_{2x}$ has its axis along $\nvec_b+\nvec_t$, at $\theta/2$ to the bottom-layer $\bm a_1$. In the resulting SLPG $^{1}3^{2}2$, $\sop{C_{2+}^s}{C_{2x}}$ selects $k_y(3k_x^2-k_y^2)$ from the two cubic harmonics allowed by $\sop{E^s}{C_{3z}}$.

For interlayer hopping $T=0$, the bands remain spin degenerate, and neither the bands nor the isoenergy surfaces show any out-of-plane spin polarization [Fig.~\ref{fig:honeycomb_controls}(b1),(b2)].

Spin-independent interlayer hopping $T_0$ splits the bands along $K_1$--$K_2$ and induces out-of-plane spin polarization [Fig.~\ref{fig:honeycomb_controls}(c1)]. Along $\Gamma$--$K_1$ and $K_2$--$\Gamma$, $s_z$ vanishes because both paths lie along twofold axes. On the innermost isoenergy contour around $\Gamma$, the out-of-plane spin polarization $s_z$ changes sign across each twofold axis as expected for $k_y(3k_x^2-k_y^2)$, exhibiting an $f$-wave pattern [Fig.~\ref{fig:honeycomb_controls}(c2)]. Including the spin-dependent hopping modifies the band splitting [Fig.~\ref{fig:honeycomb_controls}(d1)] but preserves the $f$-wave spin polarization [Fig.~\ref{fig:honeycomb_controls}(d2)].

\FloatBarrier

\section{First-principles calculations and material realizations}\label{sec:dft}

In this section, we present the first-principles computational details and electronic-structure results verifying $p_x$-wave and $f$-wave odd-parity spin polarization in twisted CoPS$_3$ and twisted MnPSe$_3$ bilayers. Using the crystal and magnetic structures from MAGNDATA~\cite{Gallego2016}, we select monolayer CoPS$_3$~\cite{Wildes2017} and MnPSe$_3$~\cite{Wiedenmann1981,Calder2021} as candidates for twisted bilayers. We consider in-plane antiferromagnetic order in both monolayers: zigzag order in CoPS$_3$ and N\'eel order on the honeycomb lattice in MnPSe$_3$.

Our density functional theory (DFT) calculations~\cite{VASP1996,PAW1994,PBE1996,Dudarev1998} use PAW-PBE pseudopotentials and a plane-wave cutoff of $400$~eV. We take $U=6$~eV for the Co and Mn $3d$ orbitals. The $k$ meshes are $3\times2\times1$ for the 280-atom twisted CoPS$_3$ bilayer supercell and $3\times3\times1$ for the 140-atom twisted MnPSe$_3$ bilayer supercell. We construct the tight-binding models using Wannier90~\cite{Wannier90} to compute the isoenergy surfaces.

\subsection{Twisted \texorpdfstring{CoPS$_3$}{CoPS3} bilayers (\texorpdfstring{$p$}{p}-wave)}\label{subsec:cops3}

\begin{figure}[htbp]
\centering
\addtolength{\abovecaptionskip}{-11pt}
\includegraphics{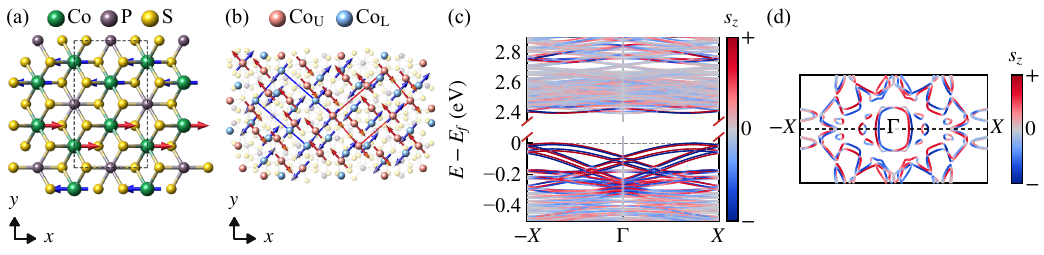}
\caption{\label{fig:sm_cops3_81}
Magnetic structures and $p_x$-wave spin polarization in twisted CoPS$_3$ bilayers. (a) Zigzag order in a monolayer. The dashed rectangle outlines the conventional cell. (b) The bilayer at the angle $\theta=81.79^\circ$ of the smallest commensurate supercell. Blue and red arrows and rectangles denote the moments and monolayer cells of the bottom and top layers, respectively. (c) Spin-resolved DFT bands near the valence- and conduction-band edges. (d) Isoenergy surface at $E-E_f=-0.2$~eV, as in Fig.~3(e) of the main text. The dashed line marks the cut in (c). Red and blue in (c) and (d) indicate positive and negative $s_z$, respectively.}
\end{figure}

We perform DFT calculations for the smallest commensurate supercell of twisted CoPS$_3$ at $\theta=81.79^\circ$. The self-consistent Co moments remain nearly collinear within each layer, deviating by less than $1^\circ$ from each layer's mean antiferromagnetic axis. The in-plane twofold axis of the monolayer gives rise to a layer-exchanging $C_{2y}$ in the bilayer [Figs.~\ref{fig:sm_cops3_81}(a) and~\ref{fig:sm_cops3_81}(b)], yielding the SLPG $^{2}2$. The spin-group operation $\sop{C_{2+}^s}{C_{2y}}$ takes $k_x$ to $-k_x$ and reverses $s_z$. The lowest-order term is therefore proportional to $k_x$, rather than $k_y$ as in the centered square model, where the twofold axis lies along $x$.

The opposite signs of $s_z$ on the two sides of $\Gamma$ are evident in the upper valence bands in Fig.~\ref{fig:sm_cops3_81}(c). The isoenergy surface at $E-E_f=-0.2$~eV exhibits the predicted $p_x$-wave spin polarization [Fig.~\ref{fig:sm_cops3_81}(d)].

\subsection{Twisted \texorpdfstring{MnPSe$_3$}{MnPSe3} bilayers (\texorpdfstring{$f$}{f}-wave)}\label{subsec:mnpse3}

For twisted MnPSe$_3$, we perform DFT calculations at the largest commensurate angle considered here, $\theta=21.79^\circ$. As in CoPS$_3$, the self-consistent Mn moments deviate by less than $1^\circ$ from their layer's mean antiferromagnetic axis.

\begin{figure}[htbp]
\centering
\addtolength{\abovecaptionskip}{-11pt}
\includegraphics{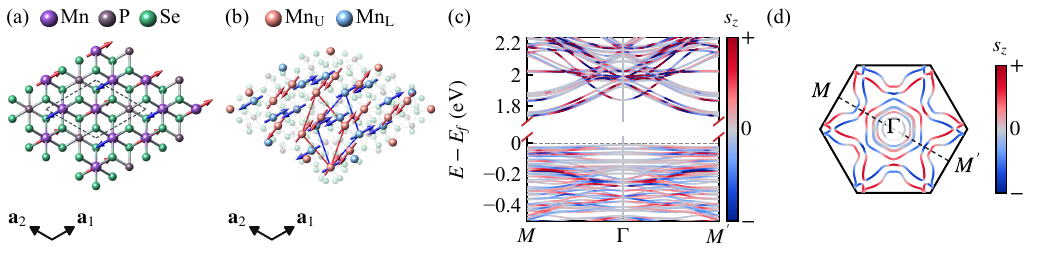}
\caption{\label{fig:sm_mnpse3_21}
Magnetic structures and $f$-wave spin polarization in twisted MnPSe$_3$ bilayers. (a) N\'eel order in a monolayer. The dashed rhombus outlines the primitive cell. (b) The bilayer at the largest commensurate angle $\theta=21.79^\circ$. Blue and red arrows and rhombuses denote the moments and monolayer cells of the bottom and top layers, respectively. (c) Spin-resolved DFT bands near the valence- and conduction-band edges. (d) Isoenergy surface at $E-E_f=-0.2$~eV, as in Fig.~3(f) of the main text. The dashed line marks the cut in (c). Red and blue in (c) and (d) indicate positive and negative $s_z$, respectively.}
\end{figure}

Monolayer MnPSe$_3$ has point group $D_{3d}$ [Fig.~\ref{fig:sm_mnpse3_21}(a)]. Twisting about a common Mn site preserves $C_{3z}$ and a layer-exchanging twofold rotation $C_{2,110}$ [Fig.~\ref{fig:sm_mnpse3_21}(b)]. The corresponding spin-group operations $\sop{E^s}{C_{3z}}$ and $\sop{C_{2+}^s}{C_{2,110}}$ generate the SLPG $^{1}3^{2}2$. The former rules out linear terms in $s_z(\bk)$, while the latter selects one of the two cubic harmonics.

Along $M$--$\Gamma$--$M'$, $s_z$ has opposite signs at opposite momenta on either side of $\Gamma$ [Fig.~\ref{fig:sm_mnpse3_21}(c)]. On the isoenergy surface at $E-E_f=-0.2$~eV, $s_z$ changes sign six times around $\Gamma$, as predicted for $f$-wave spin polarization [Fig.~\ref{fig:sm_mnpse3_21}(d)].

\FloatBarrier
\section{Interlayer coupling in the two materials}\label{sec:interlayer_check}
In this section, we construct the MoireStudio tight-binding Hamiltonians for twisted CoPS$_3$ and twisted MnPSe$_3$ bilayers and demonstrate that they accurately reproduce the DFT valence bands and symmetry-governed band dispersions. These validated Hamiltonians are then used in Sec.~\ref{sec:transport} to compute the twist-angle- and chemical-potential-dependent spin responses across multiple commensurate angles. At each twist angle, we construct the bilayer tight-binding Hamiltonian using MoireStudio~\cite{YuMoireStudio2026}. We take the intralayer terms from bilayers with aligned lattices. Within the local stacking approximation~\cite{Jung2014,YuTwist2025}, we fit the interlayer hopping parameters for each material to DFT results for different stacking configurations. For both materials, we use the general form of Eq.~\eqref{eq:T_general}, allowing the hopping parameters to depend on the orbital pair.

\begin{figure}[htbp]
\centering
\addtolength{\abovecaptionskip}{-11pt}
\includegraphics{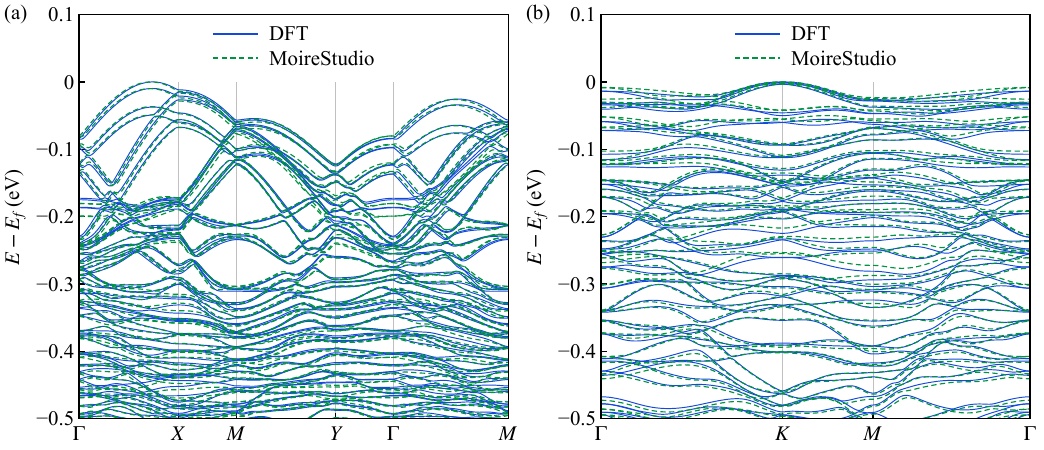}
\caption{\label{fig:sm_interlayer}
Valence bands of twisted bilayers of (a) CoPS$_3$ at the angle $\theta=81.79^\circ$ of the smallest commensurate supercell and (b) MnPSe$_3$ at the largest commensurate angle $\theta=21.79^\circ$. Blue solid lines show the DFT bands obtained by Wannier interpolation, and green dashed lines show the MoireStudio tight-binding bands.}
\end{figure}

In each panel of Fig.~\ref{fig:sm_interlayer}, the DFT and MoireStudio calculations use the same atomic and magnetic configuration. The MoireStudio bands agree closely with the DFT bands. For both materials, the maximum absolute deviation of the highest valence band along the plotted high-symmetry paths is less than 6~meV. The mean absolute errors for occupied states within 0.5~eV of the DFT valence-band maximum along these paths are 2.1 and 2.8~meV for CoPS$_3$ and MnPSe$_3$, respectively.

\FloatBarrier


\section{Twist-angle and chemical-potential dependence}\label{sec:transport}

Using the MoireStudio tight-binding models of Sec.~\ref{sec:interlayer_check}, we calculate how the Edelstein response~\cite{Edelstein1990,Chakraborty2025} in twisted CoPS$_3$ bilayers and the second-order spin current~\cite{YuTransport2026} in twisted MnPSe$_3$ bilayers vary with chemical potential $\mu$ and twist angle $\theta$.

\begin{figure}[htbp]
\centering
\addtolength{\abovecaptionskip}{-12pt}
\includegraphics{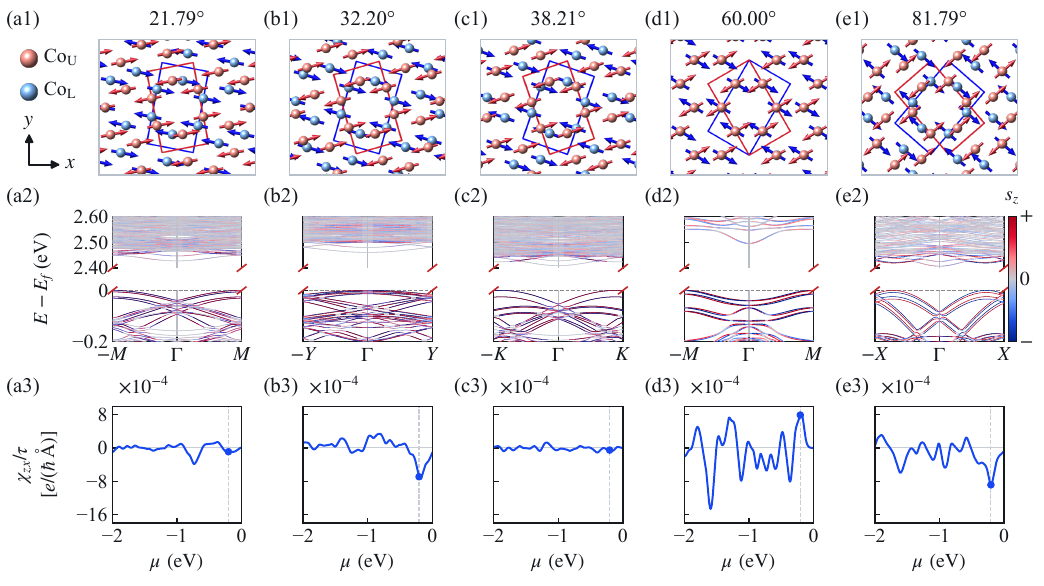}
\caption{\label{fig:sm_co_multi}
Edelstein response of twisted CoPS$_3$ bilayers. (a1)--(e1) Co sites and moments in the bottom (blue) and top (red) layers. Rectangles outline the monolayer conventional cells. For clarity, nonmagnetic atoms are omitted from the schematics, but all atoms are included in the MoireStudio calculations. (a2)--(e2) Spin-resolved bands near the gap along high-symmetry paths perpendicular to the layer-exchanging twofold axis. The endpoint labels depend on the supercell orientation. Red and blue indicate positive and negative $s_z$, respectively. (a3)--(e3) $\chi_{zx}/\tau$ versus $\mu$. Dots at $\mu\simeq-0.205$~eV give the values in Fig.~4(b) of the main text.}
\end{figure}

\begin{figure}[htbp]
\centering
\addtolength{\abovecaptionskip}{-12pt}
\includegraphics{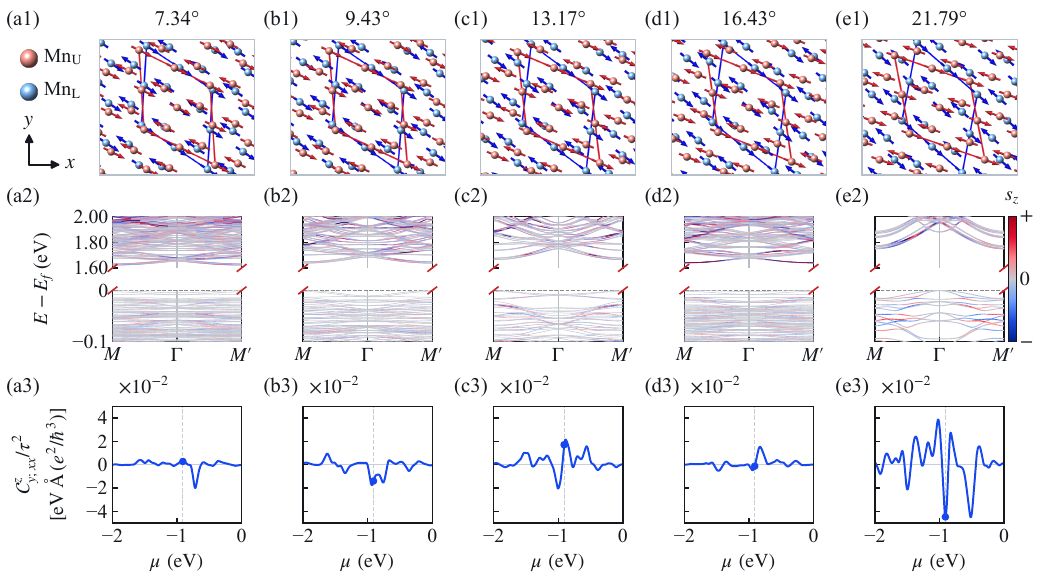}
\caption{\label{fig:sm_mn_multi}
Second-order spin current in twisted MnPSe$_3$ bilayers. (a1)--(e1) Mn sites and moments in the bottom (blue) and top (red) layers, with $x$ along a layer-exchanging axis. Rhombuses outline $2\times2$ monolayer cells. For clarity, nonmagnetic atoms are omitted from the schematics, but all atoms are included in the MoireStudio calculations. (a2)--(e2) Bands with positive (red) and negative (blue) $s_z$. (a3)--(e3) $\mathcal C_{y;xx}^z/\tau^2$ versus $\mu$. Dots at $\mu=-0.910$~eV give the values in Fig.~4(d) of the main text.}
\end{figure}

Figures~\ref{fig:sm_co_multi} and~\ref{fig:sm_mn_multi} show the magnetic structures, spin-resolved bands, and response coefficients at five commensurate twist angles for each material. The layers have no relative lateral shift. The angle from $\nvec_b$ to $\nvec_t$ is $\theta-180^\circ$ in CoPS$_3$ and $\theta$ in MnPSe$_3$. At each twist angle, we hold the magnetic order fixed and use $T=300$~K in the Fermi--Dirac distribution. We report $\chi_{zx}/\tau$ in units of $e/(\hbar\,\text{\AA})$ and $\mathcal C_{y;xx}^z/\tau^2$ in units of $\mathrm{eV}\,\text{\AA}\,e^2/\hbar^3$.

In twisted CoPS$_3$ bilayers, the Edelstein coefficient $\chi_{zx}/\tau$ changes sign with $\mu$ at all five twist angles [Fig.~\ref{fig:sm_co_multi}(a3)--(e3)]. At the angle $\theta=81.79^\circ$ of the smallest commensurate supercell, the negative peak marked in Fig.~4(a) of the main text occurs at $\mu\simeq-0.205$~eV. At this fixed chemical potential, $\chi_{zx}/\tau$ is negative at $21.79^\circ$, $32.20^\circ$, and $38.21^\circ$, positive at $60.00^\circ$, and negative again at $81.79^\circ$ [Fig.~4(b) of the main text].

In twisted MnPSe$_3$ bilayers, the second-order spin-current coefficient $\mathcal C_{y;xx}^z/\tau^2$ also changes sign with $\mu$ at all five twist angles [Fig.~\ref{fig:sm_mn_multi}(a3)--(e3)]. We fix $\mu$ at $-0.910$~eV, the position of the negative peak marked for the largest commensurate angle $\theta=21.79^\circ$ in Fig.~4(c) of the main text. The coefficient is then positive at $7.34^\circ$ and $13.17^\circ$ and negative at $9.43^\circ$, $16.43^\circ$, and $21.79^\circ$ [Fig.~4(d) of the main text].

\FloatBarrier
\bibliography{ref}